\documentclass[oneside,11pt]{article}

\usepackage{arxivpaper}

\newlength{\ciwd}
\newcommand{\ci}[1]{\expandafter\cisplit#1\relax}
\def\cisplit(#1, #2)\relax{\settowidth{\ciwd}{$-0.0000$}%
  $(\makebox[\ciwd][r]{$#1$},\makebox[\ciwd][r]{$#2$})$}

\newcommand{\gpNFeaturesGpCsv}{3{,}581}
\newcommand{\gpNBoot}{100{,}000}
\newcommand{\gpNCorpus}{1{,}004}
\newcommand{\gpNComposers}{10}
\newcommand{\gpCovSeratioBinary}{1.567}

\newcommand{\gpCovSeratioAlessandro}{1.706}
\newcommand{\gpCovWidthBinaryPct}{56.7}

\newcommand{\gpCovWidthAlessandroPct}{70.6}
\newcommand{\gpCovReps}{1{,}000}
\newcommand{\gpCorrLownAmbitus}{-0.876}
\newcommand{\gpCorrVadescTwin}{1.000}
\newcommand{\gpCorrVadescOctaves}{0.810}
\newcommand{\gpCorrTonicOnet}{0.843}
\newcommand{\gpCorrTonicChordi}{0.842}
\newcommand{\gpCorrDegoneStepwise}{-0.534}
\newcommand{\gpCorrDegsixChordi}{-0.451}
\newcommand{\gpCorrBsdynVa}{0.930}
\newcommand{\gpCorrBsdynVn}{0.842}
\newcommand{\gpCorrDynOboe}{0.605}
\newcommand{\gpNAutomlModels}{565}
\newcommand{\gpMultiNAutomlModels}{502}
\newcommand{\gpAleNAutomlModels}{865}
\newcommand{\gpPMcMax}{{<}0.0001}
\newcommand{\gpMultiNLatillaTopOpera}{20}
\newcommand{\gpMultiNMeleTopOpera}{18}
\newcommand{\gpMultiNLatillaMeleNoOpera}{28}
\newcommand{\gpPctlNonsareiSoundVaLowestNoteIndex}{$61$st}
\newcommand{\gpPctlNonsareiPartBsDynMean}{$54$th}

\newcommand{\gpPctlNonsareiScoreDegreeSixPerrelative}{$64$th}
\newcommand{\gpPctlNonsareiScoreDegreeOnePerrelative}{$41$st}
\newcommand{\gpPctlNonsareiHarmonyChordsGroupingTwoTPerTime}{$88$th}
\newcommand{\gpPctlNonsareiSoundVaDescendingIntervallicStd}{$17$th}

\newcommand{\gpPctlSperaiSoundVaLowestNoteIndex}{$25$th}

\newcommand{\gpPctlSperaiHarmonyChordsGroupingTwoTPerTime}{$92$nd}
\newcommand{\gpPctlSperaiSoundVaDescendingIntervallicStd}{$82$nd}

\newcommand{\gpPctlSperaiScoreSyllabicRatio}{$62$nd}
\newcommand{\gpPctlSperaiScoreDynMeanweighted}{$99$th}

\newcommand{\gpPctlTusaiSoundVaLowestNoteIndex}{$25$th}
\newcommand{\gpPctlTusaiPartBsDynMean}{$97$th}

\newcommand{\gpPctlTusaiHarmonyChordsGroupingTwoTPerTime}{$32$nd}
\newcommand{\gpPctlTusaiSoundVaDescendingIntervallicStd}{$94$th}

\newcommand{\gpPctlTusaiScoreIntervalPDescEightPer}{$94$th}

\newcommand{\gpPctlTusaiScoreSyllabicRatio}{$69$th}

\newcommand{\gpExSerestoTonicPct}{28.2}
\newcommand{\gpExSemaiTonicPct}{69.8}
\newcommand{\gpExGalTonicPct}{40.6}
\newcommand{\gpExPerezTonicPct}{47.6}
\newcommand{\gpExDynLaface}{49.7}
\newcommand{\gpExDynGal}{66.6}
\newcommand{\gpExDynVivisuperbo}{86.2}
\newcommand{\gpExDynHasse}{72.9}
\newcommand{\gpExSyllPerfidi}{1.038}
\newcommand{\gpExSyllGal}{1.724}
\newcommand{\gpExSyllHasse}{1.967}
\newcommand{\gpExSyllLatilla}{2.148}
\newcommand{\gpExSyllMele}{2.066}
\newcommand{\gpExSyllBach}{1.635}
\newcommand{\gpNKnown}{318}
\newcommand{\gpNUnknown}{3}
\newcommand{\gpNTotal}{321}
\newcommand{\gpNTrain}{221}
\newcommand{\gpNTest}{97}
\newcommand{\gpPTrain}{467}
\newcommand{\gpPAll}{469}

\newcommand{\gpLambdaEln}{0.113}

\newcommand{\gpNSignif}{5}
\newcommand{\gpNSignifMarginal}{48}

\newcommand{\gpZFcr}{3.464}
\newcommand{\gpMaxPctChange}{23.6}
\newcommand{\gpPropMajority}{0.506}
\newcommand{\gpNGaluppi}{157}
\newcommand{\gpNPerez}{161}

\newcommand{\gpAccMC}{0.5052}
\newcommand{\gpAccLLRaw}{0.9381}
\newcommand{\gpAccRLRaw}{0.9588}
\newcommand{\gpAccRFRaw}{0.9485}
\newcommand{\gpAccAutoMLRaw}{0.9691}
\newcommand{\gpAucMC}{0.5000}
\newcommand{\gpAucLLRaw}{0.9864}
\newcommand{\gpAucRLRaw}{0.9915}
\newcommand{\gpAucRFRaw}{0.9804}
\newcommand{\gpAucAutoMLRaw}{0.9966}
\newcommand{\gpFoneMC}{0.3356}
\newcommand{\gpFoneLLRaw}{0.9381}
\newcommand{\gpFoneRLRaw}{0.9588}
\newcommand{\gpFoneRFRaw}{0.9484}
\newcommand{\gpFoneAutoMLRaw}{0.9691}
\newcommand{\gpPRlMC}{1.0000}
\newcommand{\gpPRlLLRaw}{1.0000}

\newcommand{\gpPRlRFRaw}{1.0000}
\newcommand{\gpPRlAutoMLRaw}{0.3643}
\newcommand{\gpPFoneRlMC}{1.0000}
\newcommand{\gpPFoneRlLLRaw}{1.0000}

\newcommand{\gpPFoneRlRFRaw}{1.0000}
\newcommand{\gpPFoneRlAutoMLRaw}{0.3643}

\newcommand{\gpPBaldassareGaluppiNonsarei}{0.948}

\newcommand{\gpCilowBaldassareGaluppiNonsarei}{0.614}

\newcommand{\gpCiupBaldassareGaluppiNonsarei}{0.995}

\newcommand{\gpProbTrainNonsarei}{0.896}

\newcommand{\gpCiRlMC}{(-0.5567, -0.3505)}
\newcommand{\gpCiRlLLRaw}{(-0.0515, 0.0000)}

\newcommand{\gpCiRlRFRaw}{(-0.0309, 0.0000)}
\newcommand{\gpCiRlAutoMLRaw}{(0.0000, 0.0309)}
\newcommand{\gpCiFoneRlMC}{(-0.6818, -0.5620)}
\newcommand{\gpCiFoneRlLLRaw}{(-0.0523, 0.0000)}

\newcommand{\gpCiFoneRlRFRaw}{(-0.0320, 0.0000)}
\newcommand{\gpCiFoneRlAutoMLRaw}{(0.0000, 0.0318)}

\newcommand{\gpMultiNKnown}{482}

\newcommand{\gpMultiNTrain}{337}
\newcommand{\gpMultiNTest}{145}
\newcommand{\gpMultiPTrain}{449}
\newcommand{\gpMultiPAll}{459}

\newcommand{\gpMultiLambdaEln}{0.046}

\newcommand{\gpMultiLambdaElnTrain}{0.068}
\newcommand{\gpMultiNSignif}{4}
\newcommand{\gpMultiNSignifMarginal}{128}

\newcommand{\gpMultiNGaluppi}{157}
\newcommand{\gpMultiNLatilla}{44}
\newcommand{\gpMultiNMele}{40}
\newcommand{\gpMultiNHasse}{202}
\newcommand{\gpMultiNBach}{39}
\newcommand{\gpMultiRecallBaldassareGaluppi}{0.93}
\newcommand{\gpMultiRecallGaetanoLatilla}{0.50}
\newcommand{\gpMultiRecallGiovanniBattistaMele}{0.86}
\newcommand{\gpMultiRecallJohannAdolphHasse}{0.96}
\newcommand{\gpMultiRecallJohannChristianBach}{0.53}
\newcommand{\gpMultiAccMC}{0.3862}
\newcommand{\gpMultiAccLL}{0.7931}
\newcommand{\gpMultiAccRL}{0.8552}
\newcommand{\gpMultiAccRF}{0.7862}
\newcommand{\gpMultiAccAutoML}{0.8552}
\newcommand{\gpMultiFoneMC}{0.1114}
\newcommand{\gpMultiFoneLL}{0.6865}
\newcommand{\gpMultiFoneRL}{0.7871}
\newcommand{\gpMultiFoneRF}{0.6855}
\newcommand{\gpMultiFoneAutoML}{0.8164}
\newcommand{\gpMultiPRlMC}{1.0000}
\newcommand{\gpMultiPRlLL}{0.9981}

\newcommand{\gpMultiPRlRF}{0.9929}
\newcommand{\gpMultiPRlAutoML}{0.5809}
\newcommand{\gpMultiPFoneRlMC}{1.0000}
\newcommand{\gpMultiPFoneRlLL}{0.9932}

\newcommand{\gpMultiPFoneRlRF}{0.9758}
\newcommand{\gpMultiPFoneRlAutoML}{0.1015}

\newcommand{\gpMultiPBaldassareGaluppiSperai}{0.893}
\newcommand{\gpMultiPGaetanoLatillaSperai}{0.084}
\newcommand{\gpMultiPGiovanniBattistaMeleSperai}{0.004}
\newcommand{\gpMultiPJohannAdolphHasseSperai}{0.016}
\newcommand{\gpMultiPJohannChristianBachSperai}{0.004}
\newcommand{\gpMultiPBaldassareGaluppiTusai}{0.954}
\newcommand{\gpMultiPGaetanoLatillaTusai}{0.030}
\newcommand{\gpMultiPGiovanniBattistaMeleTusai}{0.000}
\newcommand{\gpMultiPJohannAdolphHasseTusai}{0.015}
\newcommand{\gpMultiPJohannChristianBachTusai}{0.001}
\newcommand{\gpMultiCilowBaldassareGaluppiSperai}{0.364}
\newcommand{\gpMultiCilowGaetanoLatillaSperai}{0.005}

\newcommand{\gpMultiCilowBaldassareGaluppiTusai}{0.645}

\newcommand{\gpMultiCiupBaldassareGaluppiSperai}{0.992}
\newcommand{\gpMultiCiupGaetanoLatillaSperai}{0.631}

\newcommand{\gpMultiCiupBaldassareGaluppiTusai}{0.996}

\newcommand{\gpMultiProbTrainSperai}{0.803}
\newcommand{\gpMultiProbTrainTusai}{0.965}

\newcommand{\gpMultiDiffGaluppiLatillaSperai}{0.809}
\newcommand{\gpMultiLoGaluppiLatillaSperai}{2.370}
\newcommand{\gpMultiLoCilowGaluppiLatillaSperai}{-0.599}
\newcommand{\gpMultiLoCiupGaluppiLatillaSperai}{5.338}

\newcommand{\gpMultiLoGaluppiLatillaTusai}{3.469}
\newcommand{\gpMultiLoCilowGaluppiLatillaTusai}{0.669}
\newcommand{\gpMultiLoCiupGaluppiLatillaTusai}{6.269}

\newcommand{\gpMultiCiRlMC}{(-0.5517, -0.3793)}
\newcommand{\gpMultiCiRlLL}{(-0.1103, -0.0138)}

\newcommand{\gpMultiCiRlRF}{(-0.1310, -0.0138)}
\newcommand{\gpMultiCiRlAutoML}{(-0.0345, 0.0345)}
\newcommand{\gpMultiCiFoneRlMC}{(-0.7539, -0.5767)}
\newcommand{\gpMultiCiFoneRlLL}{(-0.1903, -0.0204)}

\newcommand{\gpMultiCiFoneRlRF}{(-0.2060, -0.0006)}
\newcommand{\gpMultiCiFoneRlAutoML}{(-0.0133, 0.0841)}

\newcommand{\gpMultiAutomlLeader}{a stacked ensemble}
\newcommand{\gpAleNKnown}{676}

\newcommand{\gpAleNTrain}{472}
\newcommand{\gpAleNTest}{204}
\newcommand{\gpAlePTrain}{483}
\newcommand{\gpAlePAll}{496}

\newcommand{\gpAleLambdaEln}{0.030}

\newcommand{\gpAleNSignif}{5}
\newcommand{\gpAleNSignifMarginal}{154}

\newcommand{\gpAleNGaluppi}{157}
\newcommand{\gpAleNPerez}{161}
\newcommand{\gpAleNSarro}{61}
\newcommand{\gpAleNSchiassi}{25}
\newcommand{\gpAleNCaballone}{56}
\newcommand{\gpAleNJommelli}{216}
\newcommand{\gpAleRecallBaldassareGaluppi}{0.84}
\newcommand{\gpAleRecallDavidePerez}{0.94}
\newcommand{\gpAleRecallDomenicoNataleSarro}{0.75}
\newcommand{\gpAleRecallGaetanoMariaSchiassi}{0.67}
\newcommand{\gpAleRecallMicheleCaballone}{0.67}
\newcommand{\gpAleRecallNiccolJommelli}{0.94}
\newcommand{\gpAleAccMC}{0.3088}
\newcommand{\gpAleAccLL}{0.8627}
\newcommand{\gpAleAccRL}{0.8676}
\newcommand{\gpAleAccRF}{0.7598}
\newcommand{\gpAleAccAutoML}{0.8676}
\newcommand{\gpAleFoneMC}{0.0787}
\newcommand{\gpAleFoneLL}{0.8304}
\newcommand{\gpAleFoneRL}{0.8339}
\newcommand{\gpAleFoneRF}{0.5475}
\newcommand{\gpAleFoneAutoML}{0.8344}
\newcommand{\gpAlePRlMC}{1.0000}
\newcommand{\gpAlePRlLL}{0.6271}

\newcommand{\gpAlePRlRF}{1.0000}
\newcommand{\gpAlePRlAutoML}{0.5511}
\newcommand{\gpAlePFoneRlMC}{1.0000}
\newcommand{\gpAlePFoneRlLL}{0.5506}

\newcommand{\gpAlePFoneRlRF}{1.0000}
\newcommand{\gpAlePFoneRlAutoML}{0.4873}

\newcommand{\gpAlePBaldassareGaluppiNonsarei}{0.832}
\newcommand{\gpAlePDavidePerezNonsarei}{0.046}
\newcommand{\gpAlePDomenicoNataleSarroNonsarei}{0.026}
\newcommand{\gpAlePGaetanoMariaSchiassiNonsarei}{0.007}
\newcommand{\gpAlePMicheleCaballoneNonsarei}{0.019}
\newcommand{\gpAlePNiccolJommelliNonsarei}{0.069}
\newcommand{\gpAleCilowBaldassareGaluppiNonsarei}{0.314}
\newcommand{\gpAleCilowDavidePerezNonsarei}{0.003}

\newcommand{\gpAleCilowNiccolJommelliNonsarei}{0.004}
\newcommand{\gpAleCiupBaldassareGaluppiNonsarei}{0.982}
\newcommand{\gpAleCiupDavidePerezNonsarei}{0.450}

\newcommand{\gpAleCiupNiccolJommelliNonsarei}{0.559}
\newcommand{\gpAleProbTrainNonsarei}{0.713}
\newcommand{\gpAleDiffGaluppiJommelliNonsarei}{0.762}
\newcommand{\gpAleLoGaluppiJommelliNonsarei}{2.484}
\newcommand{\gpAleLoCilowGaluppiJommelliNonsarei}{-0.497}
\newcommand{\gpAleLoCiupGaluppiJommelliNonsarei}{5.464}
\newcommand{\gpAleCiRlMC}{(-0.6324, -0.4853)}
\newcommand{\gpAleCiRlLL}{(-0.0490, 0.0392)}

\newcommand{\gpAleCiRlRF}{(-0.1667, -0.0539)}
\newcommand{\gpAleCiRlAutoML}{(-0.0343, 0.0343)}
\newcommand{\gpAleCiFoneRlMC}{(-0.8204, -0.6513)}
\newcommand{\gpAleCiFoneRlLL}{(-0.0583, 0.0511)}

\newcommand{\gpAleCiFoneRlRF}{(-0.3736, -0.1772)}
\newcommand{\gpAleCiFoneRlAutoML}{(-0.0692, 0.0790)}

\newcommand{\gpVoteLlNonsarei}{G}

\newcommand{\gpVoteRlNonsarei}{G}

\newcommand{\gpVoteRfNonsarei}{G}

\newcommand{\gpVoteAutomlNonsarei}{G}

\newcommand{\gpNNoTempo}{20}
\newcommand{\gpDblGalPct}{70.7}
\newcommand{\gpDblPerezPct}{73.8}
\newcommand{\gpDblHassePct}{59.3}
\newcommand{\gpDblNonsareiPct}{70.0}

\newcommand{\gpDblLafacePct}{78.4}
\newcommand{\gpDblVivisuperboPct}{54.4}
\newcommand{\gpNTonicGal}{12{,}698}
\newcommand{\gpNTonicPerez}{13{,}637}
\newcommand{\gpInvGalFirstPct}{30.7}
\newcommand{\gpInvPerezFirstPct}{22.5}
\newcommand{\gpInvGalSecondPct}{3.0}
\newcommand{\gpInvPerezSecondPct}{4.8}
\newcommand{\gpNNoviolaGal}{3}
\newcommand{\gpNNoviolaPerez}{2}
\newcommand{\gpNNoviolaJommelli}{11}
\newcommand{\gpNNoviolaCaballone}{9}

\title{By Baldassare Galuppi? Inferring the authorship of three untraceable \textit{opera seria} arias}
\author{Ana Llorens\aff{1,2,*}, Eduardo Garc\'ia-Portugu\'es\aff{3}, and \'Alvaro Torrente\aff{1,2}}
\affiliations{%
  \footnotetext[1]{Department of Musicology, Universidad Complutense de Madrid (Spain).}%
  \footnotetext[2]{Instituto Complutense de Ciencias Musicales, Madrid (Spain).}%
  \footnotetext[3]{Department of Statistics, Universidad Carlos III de Madrid (Spain).}%
  {\footnotetext{Corresponding author. e-mail: \href{mailto:allorens@ucm.es}{allorens@ucm.es}.}}%
}
\keywords{Classification; Composer identification; Logistic regression; Opera seria; Pietro Metastasio}

\begin{document}

\ifmain

\maketitle

\begin{abstract}
  Over a thousand opera scores set Pietro Metastasio's \textit{drammi} in the eighteenth century, yet many became scattered, lost, or misattributed. This work investigates three Metastasian arias of doubtful authorship. The first, `Non sarei sì sventurata' from an \textit{Alessandro nell'Indie} setting, is wrongly ascribed to Felice Alessandri; on musicological grounds, we weigh Baldassare Galuppi against Davide Perez and others. The other two arias, `Sperai vicino il lido' and `Tu sai chi son; tu sai' from \textit{Demofoonte}, are attributed to Galuppi yet unconventional in his style; we weigh him against contemporary \textit{opera seria} composers. Using features from a corpus of $\gpNCorpus$ arias by $\gpNComposers$ composers, we compare several classifiers and adopt ridge multinomial logistic regression, which admits interpretable coefficients and which no benchmark significantly outperforms. To quantify the model's uncertainty, we derive asymptotic confidence intervals for its coefficients and predictions. Galuppi emerges as the most likely composer of all three arias, with probability $\gpPBaldassareGaluppiNonsarei$ for the anonymous one and Gaetano Latilla as the only alternative that the confidence intervals cannot exclude for `Sperai vicino il lido'. The viola part-writing and the weight of the tonic most distinguish his style from Perez's, and the dynamic level from Hasse's and Latilla's.
\end{abstract}
\printkeywords

\section{Introduction}
\label{sec:intro}

The eighteenth century witnessed a dramatic expansion of Italian opera production, both within Italy and across the European continent, from Portugal and Spain to Russia and the British Isles. Its dominant type was the so-called \textit{opera seria}, characterised by elevated subject matter and noble characters, and structured as a sequence of recitatives, which advanced the dramatic narrative, and arias, self-contained moments in which characters expressed their innermost emotions. Among the librettists who supplied its texts, Pietro Metastasio (1698--1782) stands out as arguably the most influential of the time: nearly $30\pct$ of the Italian \textit{opera seria} repertoire was set to his texts, and hundreds of composers wrote music for his twenty-six \textit{drammi per musica}---with \textit{Alessandro nell'Indie} and \textit{Demofoonte} among the most prominent---resulting in multiple musical settings of a relatively small corpus of opera texts.

The production and archival practices of this repertoire, described in Section~\ref{sec:usecase}, together fostered conditions ripe for composer misattribution or loss of authorship. Even later annotations added to manuscripts may have attributed an aria incorrectly, possibly to boost its appeal by association with a more renowned composer. The Metastasian corpus is a particularly complex case for authorship attribution, as individual composers sometimes created several versions of the same \textit{dramma} (libretto text). Among the complete catalogues of Metastasio's sources~\citep{Metastasio}, we have identified three arias with unclear authorship. While the first aria remains unattributable by traditional musicological analysis, the second and third are attributed to the Italian composer Baldassare Galuppi, yet both diverge notably from his typical operatic idiom.

Composer misattribution is, more broadly, a long-standing problem that transcends genres and periods. Baroque sacred music offers the best-known cases: numerous works were wrongly attributed to J.S.~Bach, often for the prestige of his name \citep{Cudworth1954, Kranenburg2008}, and G.B.~Pergolesi's sacred compositions were similarly misattributed until stylistic and archival analysis cleared their authorship \citep{Bacciagaluppi}. The same happened to the keyboard repertoire of J.P.~Sweelinck and his circle \citep{Schulenberg}, to pieces once believed to be by Josquin des Prez \citep{Brinkman2016}, and, through metadata loss on digital platforms, to film and pop musics \citep{Harvey2018}.

Attempts at quantifying musical style date back to the mid-twentieth century \citep{Youngblood1958}, but they have mainly explored well-represented composers such as J.S.~Bach, Haydn, Mozart, and Beethoven \citep{Hillewaere, Velarde2018, verma2019convolutional,KempfertMozart2020}. Automatic attribution is therefore dependent on a small and exceptionally well-resourced canon.

Two types of methods dominate the computational-musicology literature on attribution. The first applies supervised classifiers (e.g., support vector machines, decision trees, or neural networks) to handcrafted features such as n-gram distributions, pitch-class interval profiles, or rhythmic patterns. In this line, \citet{KranenburgBaker2005} and \citet{Kranenburg2008} analysed Baroque fugues, while jSymbolic features \citep{mckay2018jsymbolic} have been applied to Renaissance and Iberian mass repertories \citep{cuenca-rodriguez2021exploring}. The second type learns representations end to end: \citet{verma2019convolutional} dispensed with feature engineering and trained convolutional neural networks directly on a binary encoding of the pitches and note values of full scores.

Both methods tend to be judged by accuracy. However, even if the gain is real ($81.7\pct$ over nineteen composers for the latter example), it is often bought at the cost of interpretability: such a network reports how confidently it separates two composers, not which stylistic traits support the separation---and it is the latter that has musicological meaning. Along these lines, \citet{Simonetta} argues that classifiers trained within a necessarily biased canon may owe their accuracy to corpus-specific regularities rather than to stylistic understanding, and emphasises the need for carefully curated datasets, as well as for true interdisciplinary work.

In this paper, we address these concerns by examining three arias. The repertoire is not the well-resourced canon but mid-eighteenth-century \textit{opera seria}, for which wholly authoritative sources have not always survived. Moreover, contemporary listeners themselves heard their potential composers as sharing stylistic traits. Thus, the attribution task must be a graded statement, and it must remain legible enough to be discussed in musicological terms, naming which features separate the composers and how. Our answer is to report authorship probabilities with confidence intervals, rather than bare composer labels.

This work contributes, first of all, a new attribution problem for the automatic identification of composers: three doubtful arias from mid-eighteenth-century \textit{opera seria}, a repertoire and source situation scarcely covered by the attribution literature reviewed above. Its second contribution is methodological: a ridge multinomial logistic regression whose coefficients and predicted class probabilities carry asymptotic confidence intervals, not readily available off the shelf, with the stylistic markers selected under multiplicity control. Random forests and Automated Machine Learning (AutoML) \citep{LeDell2020} benchmark its predictive performance.

Section~\ref{sec:usecase} presents the musicological case for the three arias, Section~\ref{sec:methods} summarises the data and the statistical methods, Sections~\ref{sec:results} and~\ref{sec:disc} present and discuss the results, and Section~\ref{sec:conc} concludes. The Supplementary material details the data preparation and the methods, derives the asymptotic inference, evaluates its coverage, and lists the correlated features behind the stylistic markers.

\section{Three untraceable opera arias}
\label{sec:usecase}

Attributing an aria in the \textit{opera seria} repertoire depends on how its sources came into being. Tight production schedules and the rapid turnover of performances within a theatre's season meant that rehearsals were conducted quickly, from manuscript parts (or \textit{particelle}) copied for the orchestra musicians out of a mostly complete general score---sometimes lacking the wind and percussion parts---itself written by a professional scribe from the composer's autograph. The parts have rarely survived, whereas general scores were more often preserved in theatre archives and thus constitute the primary source type for this repertoire. After a premiere, a version might circulate elsewhere, works by more esteemed composers being revived more frequently and over longer periods. Occasionally an entire version was re-staged unchanged, but more often only select arias and recitatives were reused, with new pieces composed ad hoc---typically by local composers, many of whom remain unidentified---for the new production, orchestra, or cast. At times the singers themselves requested a particular aria they had performed previously, in a different setting of the same or even of another opera text; this singer-borne transmission underlies several of the candidacies weighed below.

\subsection{An anonymous `Non sarei sì sventurata'}

The source for the first aria is preserved in the Bibliothèque nationale de France under call number AB O-156, containing a setting of Metastasio's \textit{Alessandro nell'Indie} assembled from pieces by different composers. It carries a typical modern pencil annotation by a librarian attributing the music to Felice Alessandri (1747--1798)---see Figure~\ref{fig:Francems}---yet musicological inspection places its compositional style squarely in the late 1730s or 1740s. Stylistic considerations and collation with other ascertained sources indicate that most of the music of the manuscript belongs to Baldassare Galuppi's (1706--1785) second (1755) setting: of the two settings of `Se possono tanto' that the source transmits, one is by Davide Perez (1711--1778) and the other comes from Galuppi's first version; the duet `Se mai turbo il tuo riposo' is an isolated addition by Johann Christian Bach (1735--1782); and the only aria whose composer remains unknown is `Non sarei sì sventurata' \citep[p.~171]{Alessandro}. The manuscript thus gathers arias from already premiered versions, in the manner of a \textit{pasticcio}---a version of a \textit{dramma} assembled from such pieces---although whether it stems from one performed as such cannot be established.

\begin{figure}[!h]
    \centering
    \includegraphics[width=\textwidth, keepaspectratio]{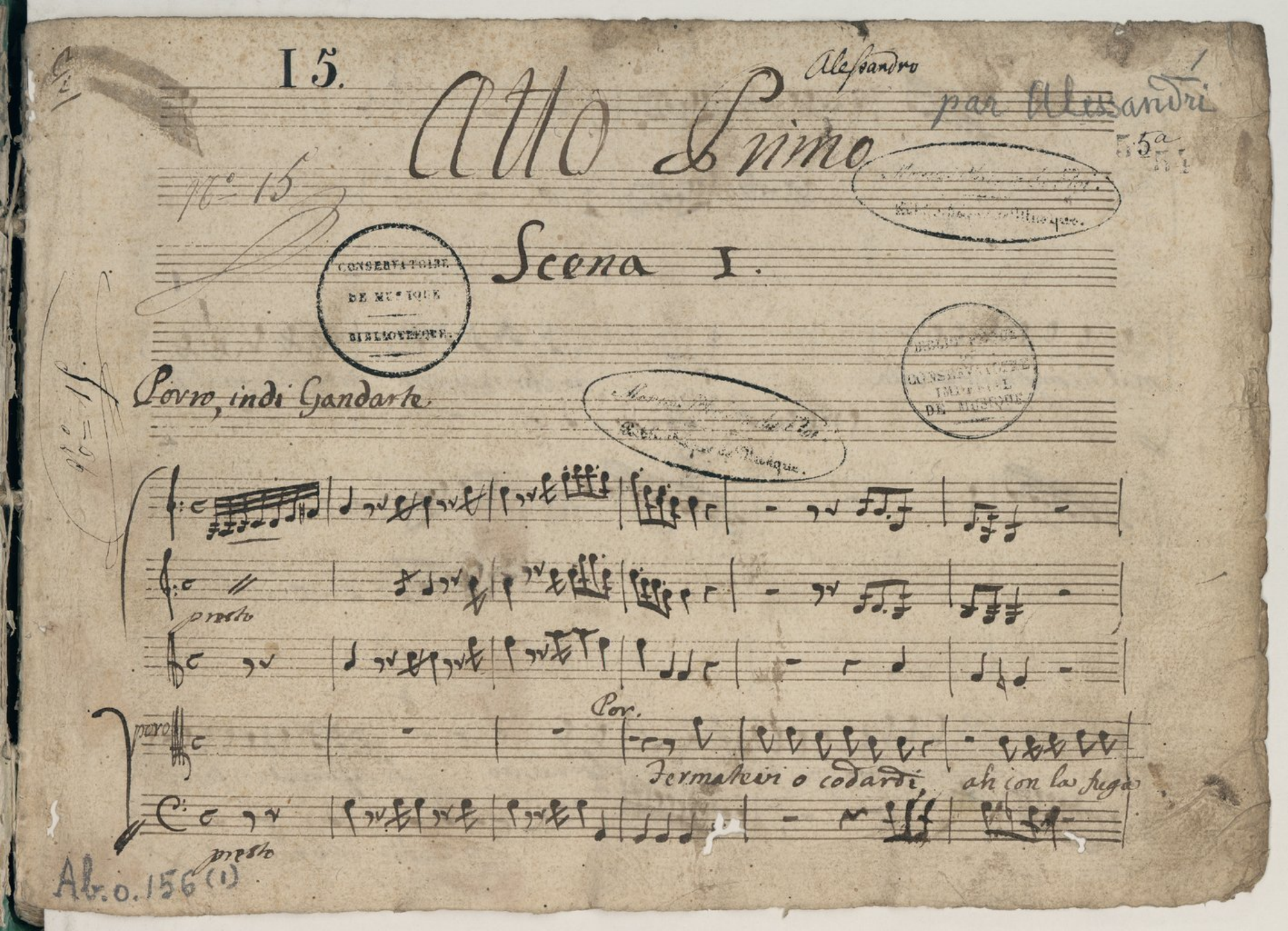}
    \caption{Manuscript at the Bibliothèque nationale de France, F-Pn AB O-156, with a pencil annotation (`par Alessandri') on the upper right corner attributing the music to Felice Alessandri (1747--1798). Source: \url{https://gallica.bnf.fr/ark:/12148/btv1b8572219n}.
    }
    \label{fig:Francems}
\end{figure}

The authorship of `Non sarei sì sventurata' is precisely what traditional musicological collation methods cannot determine. No further source for this aria as composed by Alessandri has been preserved~\citep[p.~171]{Alessandro}, and the style of the piece differs clearly from his other operas and from the style of the 1780s, the time in which he was active, so we discard his authorship on musicological grounds; Johann Christian Bach can be discarded too, as his only setting of \textit{Alessandro nell'Indie} (from 1762) is preserved in full in several manuscripts. Perez and Galuppi are harder to discard or confirm: each set the text twice, and as their latter settings, preserved in full, have a different `Non sarei sì sventurata', only their first settings remain possible origins (Table~\ref{tab:candidates-ale}).

For Perez's first setting (Genoa, 1744), the drama's sources cannot ascertain that the excerpts performed in its revivals---Naples, 4 Nov.~1749; Milan, 23 Jan.~1752; and Genoa, 1745 and 1751 \citep[pp.~138--140]{Alessandro}---were included in the 1744 version, or even that they are by Perez. The sources closest to the premiere are two manuscripts of the 1749 Naples revival \citep[p.~139]{Alessandro}, in Vienna (Österreichische Nationalbibliothek, A-Wn Mus.Hs.18035) and Berkeley (University of California, US-BEm MS 4), but given the substitution and \textit{pasticcio} practices described above, their `Non sarei sì sventurata' need not be the one sung in 1744.

The two manuscripts of Galuppi's first version (Mantua, 1738) \citep[p.~129]{Alessandro}, at the Biblioteca da Ajuda in Lisbon (P-La 44-VI-53/54/55) and the Library of Congress in Washington (US-Wc M1500.G2 A4) \citep[p.~131]{Alessandro}, lack some of the arias included in the libretto of the premiere, and thus presumably performed in 1738, among them `Non sarei sì sventurata'. As no separate manuscript for this particular aria has been preserved either, we cannot determine whether our anonymous piece coincides with this `lost' aria by Galuppi. However, the compositional style of the anonymous aria is similar to that of other operas written by Galuppi in the first half of the century---such as \textit{Adriano in Siria} and \textit{Didone abbandonata}, both from 1740, and \textit{Demofoonte}, from 1749. For this reason, and as most of its manuscript is Galuppi's, we posit Galuppi as the most plausible composer, hence dating the aria to 1738.

The possible attribution to Perez stems from the manuscript source itself. Works by Galuppi were, moreover, performed in Lisbon during Perez's tenure there \citep[p.~27]{jackson1967perez}, so the two composers' music demonstrably coexisted in the same repertories. Other composers, in turn, set \textit{Alessandro nell'Indie} in the years around 1738 and no complete score of their settings survives, Niccolò Jommelli's first version (1743) among them \citep[pp.~126--138]{Alessandro}. Michele Caballone also set the text in the period, but his setting survives complete (F-Pn MS-2021), which excludes him as a candidate. Table~\ref{tab:candidates-ale} collects the composers with lost settings that have enough arias in the corpus to be tested, together with Galuppi and Perez. The others are absent from the corpus or have eight arias at most: Giovanni Battista Pescetti (Venice, 1732), Francesco Mancini (Naples, 1732), Antonio Bioni (Wrocław and Prague, 1734), Egidio Romualdo Duni (Prato, 1736, attribution uncertain), Annibale Pio Fabbri (Lisbon, 1740), and Pietro Pulli (Modena, 1741), whose settings survive in excerpts or only in their librettos.

\begin{table}
    \scriptsize
    \centering
    \caption{Candidate composers of `Non sarei sì sventurata' testable in the corpus of Section~\ref{sec:methods}, in both the binary and the six-class problems (first block) or in the six-class problem only (second block). `Arias' gives the number of arias available in the corpus. The singers shared with Galuppi's and Perez's productions are taken from the casts in the Corago database (\url{https://corago.unibo.it}).}
    \label{tab:candidates-ale}
    \begin{tabular}{>{\raggedright\arraybackslash}p{2.2cm}c>{\raggedright\arraybackslash}p{2.0cm}>{\raggedright\arraybackslash}p{3.8cm}>{\raggedright\arraybackslash}p{3.4cm}}
    \toprule
    Composer & Arias & \textit{Alessandro nell'Indie} setting & Link to F-Pn AB O-156 and to Galuppi's and Perez's productions & Source situation \\
    \midrule
    \multicolumn{5}{l}{\textit{Binary and six-class problems}} \\
    Baldassare Galuppi (1706--1785) & $\gpAleNGaluppi$ & Mantua, 14 Jan.~1738; Venice, 6 May 1755 & Most of the manuscript is his music, and the aria is listed in the libretto of his 1738 setting, where Francesca Poli sang its role, Erissena. & The two 1738 scores lack the aria; the 1755 setting is preserved in full, with a different `Non sarei sì sventurata'. \\ \addlinespace
    Davide Perez (1711--1778) & $\gpAleNPerez$ & Genoa, 1744; Lisbon, 31 Mar.~1755 & One of the two settings of `Se possono tanto' in the manuscript is his. & No complete source of the 1744 setting, only manuscripts of its 1749 Naples revival; the 1755 setting is preserved in full, with a different `Non sarei sì sventurata'. \\
    \midrule
    \multicolumn{5}{l}{\textit{Six-class problem only}} \\
    Niccolò Jommelli (1714--1774) & $\gpAleNJommelli$ & Ferrara, 26 Dec.~1743 & Domenico Bonifacio sang in his premiere and in Galuppi's 1738 premiere. & Excerpts only of the first version; the second (Stuttgart, 1760) is preserved in full. \\ \addlinespace
    Domenico Natale Sarro (1679--1744) & $\gpAleNSarro$ & Naples, 20 Jan.~1743 & Caffarelli sang in his premiere and in Perez's 1755 Lisbon premiere. & Excerpts only. \\ \addlinespace
    Gaetano Maria Schiassi (1698--1754) & $\gpAleNSchiassi$ & Bologna, 19 Feb.~1734; Lisbon, 1736 & --- & Excerpts only. \\ \addlinespace
    Michele Caballone (1692--1740) & $\gpAleNCaballone$ & Naples or Palermo, 1740 & --- & Complete score (F-Pn MS-2021), which excludes him; retained as a control. \\
    \bottomrule
    \end{tabular}
\end{table}

\subsection{Two unconventional arias from Galuppi's 1749 \emph{Demofoonte}}

Another case that raises suspicion about correct authorship attribution is Galuppi's 1749 setting of Metastasio's \textit{Demofoonte}, premiered at the Teatro del Buen Retiro in Madrid on 18 Dec.~1749 \citep[p.~337]{Demofoonte} and for which no complete manuscript has been preserved. This setting was revived in Madrid on several occasions, as well as in other Spanish cities even after Galuppi produced a second version of \textit{Demofoonte} with new music for Padua in 1758 \citep[p.~340]{Demofoonte}. Revivals of this kind routinely drew on the substitutions described above \citep{polin2008luna}, and the scale of the phenomenon could be considerable \citep[p.~263]{mellaceViriate}. Furthermore, parts of Galuppi's first \textit{Demofoonte} were included in a \textit{pasticcio} with music by Niccolò Jommelli, Johann Adolf Hasse, and Christoph Willibald Gluck (1714--1787), premiered at the King's Theatre in the Haymarket, London, on 9 Dec.~1755 \citep[pp.~345--346]{Demofoonte}. The 1755 Walsh print of its favourite songs includes a `Tu sai chi son; tu sai' by an unknown composer \citep[p.~346]{Demofoonte}---that is, one of the two doubtful aria texts examined below was already circulating in London in 1755 explicitly without an author.

The Madrid production is not credited to Galuppi alone: the source catalogue files it as `mus.\ by B.~Galuppi and G.~B.~Mele' \citep[pp.~337--338]{Demofoonte}, Giovanni Battista Mele (1693/1701--after 1752) being a Neapolitan composer then in the service of the Madrid court. Dual credits of this kind normally reflect a local reworking---arguably a substantial number of new recitatives and/or arias were written by a resident composer---rather than joint authorship; see \citet{leza1998metastasio}. That reading does not remove the difficulty, however, since the numbers added or replaced locally may also be transmitted by later collections as separate arias: any aria surviving from the Madrid production could in principle be Mele's rather than Galuppi's, and he is therefore retained below as a further~candidate.

With no complete manuscript for Galuppi's 1749 premiere, the arias survive only in later compilations, which by nature are less reliable in terms of authorship~\citep[pp.~339--340]{Demofoonte}. For an aria transmitted under Galuppi's name we can therefore discard only its belonging to the second version (1758); its use in the first setting remains conjectural. Two of these arias---`Sperai vicino il lido' and `Tu sai chi son; tu sai'---need further assessment as regards their authorship: besides having no other known sources, they are relatively divergent from Galuppi's overall style in the 1740s, especially because of the higher number of tempo and metric contrasts within each piece. Both manuscripts are aria collections held at the Sächsische Landesbibliothek---Staats- und Universitätsbibliothek in Dresden (D-Dl Mus.2973-F-10,1 and D-Dl Mus.2973-F-10,2, respectively). Two singers could have carried them there: Regina Mingotti and Angelo Maria Monticelli (see Table~\ref{tab:candidates}).

On these grounds, besides Galuppi, nine composers are plausible authors of the two arias: Mele, on the strength of the Madrid credit just described, and eight more on the grounds of singer-borne transmission set out above. Three of the eight, Gioacchino Cocchi (1712--1796), Gennaro Manna (1715--1779), and Antonio Mazzoni (1717--1785), are nonetheless set aside: their settings, in Venice, Turin, and Parma, postdate the Madrid production, and Cocchi's and Manna's preserve their own `Tu sai chi son; tu sai' \citep[p.~343]{Demofoonte}. Table~\ref{tab:candidates} collects Galuppi and the four other candidates with enough arias in the corpus to be tested. The remaining two cannot be tested: Pietro Vincenzo Chiocchetti (Genoa, 1735), whose setting survives only in its libretto \citep[p.~318]{Demofoonte}, Anna Peruzzi, Galuppi's Creusa in 1749, having sung Dircea in it; and Giuseppe Ferdinando Brivio (Turin, 1738), with two arias in the corpus, whose Cremona revival (1752) shared Rosa Curioni with Galuppi's Prague revival (1760).

\begin{table}
    \scriptsize
    \centering
    \caption{Candidate composers of `Sperai vicino il lido' and `Tu sai chi son; tu sai' testable in the corpus of Section~\ref{sec:methods}. `Arias' gives the number of arias available in the corpus. Casts are taken from the Corago database (\url{https://corago.unibo.it}).}
    \label{tab:candidates}
    \begin{tabular}{>{\raggedright\arraybackslash}p{2.2cm}c>{\raggedright\arraybackslash}p{2.0cm}>{\raggedright\arraybackslash}p{3.8cm}>{\raggedright\arraybackslash}p{3.4cm}}
    \toprule
    Composer & Arias & \textit{Demofoonte} setting & Link to Galuppi's productions & Source situation \\
    \midrule
    Baldassare Galuppi (1706--1785) & $\gpMultiNGaluppi$ & Madrid, 18 Dec.~1749, jointly with Mele; Padua, c.~13 Jun.~1758 & In the 1749 premiere Giovanni Manzoli (Timante) sang `Sperai vicino il lido', and Anna Peruzzi (Creusa) `Tu sai chi son; tu sai'. & No complete source of the 1749 production survives, and both doubtful arias survive only in a Dresden aria collection; the 1758 version is preserved in full. \\ \addlinespace
    Johann Adolf Hasse (1699--1783) & $\gpMultiNHasse$ & Dresden, 9 Feb.~1748; Venice, 26 Dec.~1748 & Galuppi allegedly in Venice at the second premiere; Dresden holds the sources of both doubtful arias; Regina Mingotti, Creusa in his Dresden premiere (1748), sang in Madrid from 1752 \citep[pp.~156--157]{cotarelo1917}. & Both versions preserve a `Tu sai chi son; tu sai', which rules him out for that aria. \\ \addlinespace
    Johann Christian Bach (1735--1782) & $\gpMultiNBach$ & None & Documented \textit{arie sciolte} on \textit{Demofoonte} texts; Monica Bonanni, Creusa in Galuppi's Bologna revival (1756), was Creusa again in the Milan setting that took his `Misero pargoletto'. & `Misero pargoletto', inserted in Ferradini's Milan setting (1758) \citep[p.~348]{Demofoonte}; `Per lei fra l'armi dorme il guerriero' as \textit{aria sciolta} \citep[p.~372]{Demofoonte}. \\ \addlinespace
    Giovanni Battista Mele (1693/1701--after 1752) & $\gpMultiNMele$ & Madrid, 18 Dec.~1749, jointly with Galuppi & Court composer in Madrid, paid to adapt the score that Galuppi sent \citep[p.~142]{cotarelo1917}; Peruzzi and Manzoli also led his own court works. & No complete source. \\ \addlinespace
    Gaetano Latilla (1711--1788) & $\gpMultiNLatilla$ & Venice, 26 Dec.~1737 & Galuppi living in Venice at the premiere \citep[p.~34]{miggiani2010galuppi}; five new arias for the Naples 1750 production of Hasse's setting, among them a `Sperai vicino il lido' \citep[p.~332]{Demofoonte}; Manzoli had sung in two of his premieres; Monticelli, Timante in Naples (1750), in Dresden from 1753. & Neither doubtful aria survives. \\
    \bottomrule
    \end{tabular}
\end{table}

Although his own sources rule Hasse out for `Tu sai chi son; tu sai' (Table~\ref{tab:candidates}), our aria of that title resembles his in the change of tempo within the A section and in some motives at the ends of phrases; and in his second version (Venice, 1748), whose attribution to him is not fully secure \citep[p.~332]{Demofoonte}, `Sperai vicino il lido' was substituted for `Del cielo sdegnato', so we do not know whether it was originally planned for Act I-scene 4 and then discarded. Dresden, where the sources of both doubtful arias are held, was Hasse's own court, so the same fact that makes him a plausible author also makes him a plausible influence on how the arias were copied there.

Latilla, in turn, is, together with Mele, the strongest of the candidates on documentary grounds, his `Sperai vicino il lido' for Naples being an isolated \textit{Demofoonte} aria on one of our very texts (Table~\ref{tab:candidates}).

Two prominent contemporaries are, by contrast, excluded from the outset. The sources for Niccolò Jommelli's and Christoph Willibald Gluck's settings of \textit{Demofoonte} have been preserved in full \citep[pp.~324, 327--329]{Demofoonte}, and it was not their practice to compose \textit{arie sciolte}, so neither of them is retained as a candidate.

\section{Data and methods}
\label{sec:methods}

The three attributions rest on three classification problems over arias with known authorship, with $K=2$, $6$, and $5$ candidate composers. The binary problem, for the anonymous aria, opposes the $\gpNGaluppi$ arias by Galuppi to the $\gpNPerez$ by Perez, all from Metastasian \textit{drammi per musica} (\textit{Adriano in Siria}, \textit{Didone abbandonata}, \textit{Alessandro nell'Indie}, \textit{Demofoonte}, and \textit{Artaserse}). The six-class problem places the same aria among the $\gpAleNKnown$ arias by the composers of Table~\ref{tab:candidates-ale}, Caballone being retained as a control, and the five-class problem places the two \textit{Demofoonte} arias among the $\gpMultiNKnown$ arias by the candidates of Table~\ref{tab:candidates}. Latilla's and Mele's arias are not restricted to Metastasian dramas and concentrate in few productions: $\gpMultiNLatillaTopOpera$ of Latilla's come from a single \textit{Antigono} (Naples, 1775), and $\gpMultiNMeleTopOpera$ of Mele's from a single \textit{Angelica e Medoro} (Madrid, 1747), most of his others coming from two \textit{serenate} of 1744 (Section~\ref{sec:data}).

For each opera, the source most plausibly used for its premiere according to the catalogue of \citet{Metastasio} was engraved, revised in several stages against the musical source and the libretto, exported to MusicXML and MuseScore, and annotated harmonically following the DCML standard \citep{neuwirth,hentschel}; see \citet{didone} for the whole process. Where a source specifies no viola part, as in $\gpNNoviolaGal$ of Galuppi's arias, $\gpNNoviolaPerez$ of Perez's, $\gpNNoviolaJommelli$ of Jommelli's, $\gpNNoviolaCaballone$ of Caballone's, and both doubtful \textit{Demofoonte} arias (Section~\ref{sec:data}), the edition has the violas double the \textit{basso} at the octave. In Section~\ref{sec:disc}, a viola note counts as doubling the bass when a bass note of the same pitch class, at the unison or the octave, sounds with it. From these files, $4{,}372$ features on harmony, rhythm, texture, range, dynamics (with the dynamic markings mapped to decibels), and melody were extracted with \texttt{musif}~1.4.1 \citep{llorens2023musif}, with the repeats unfolded, and $\gpNFeaturesGpCsv$ of them entered the analysis (Section~\ref{sec:data}). Feature names state their scope first, \texttt{Score} for the whole score, \texttt{Sound} for an instrument family, or \texttt{Part} for a single part (\texttt{SoundVn} gathers the two violin staves, \texttt{PartVnI} covers the first violins alone), and then the quantity; \texttt{Harmony} features, drawn from the harmonic annotations, apply to the whole score, and their \texttt{PerTime} shares weight each annotation by its duration.

The three problems follow the same pipeline (Sections~\ref{sec:statanalysis}--\ref{sec:modcomp}). The features are filtered for low variance, missingness, and high correlation, imputed, and standardised, leaving $p=\gpPTrain$, $\gpAlePTrain$, and $\gpMultiPTrain$ predictors on the training subsets of the binary, six-class, and five-class problems, respectively. The arias with known authorship are split once, stratified by composer, into training ($70\pct$) and test ($30\pct$) subsets. The split is not blocked by opera, so the test metrics measure how well the models discriminate the composers within the corpus, not how they would transfer to an unseen production. Ridge (RL) and lasso (LL) (multinomial) logistic regression \citep{glmnet}, random forests (RF) \citep{breiman2001random}, and an AutoML search \citep{LeDell2020} are tuned on the training subset by stratified $10$-fold cross-validation, and then compared on the test subset, with each other and with a majority-class (MC) baseline, in accuracy (Acc) and macro $\mathcal{F}_1$, through bootstrap confidence intervals and one-sided tests on the differences.

The model adopted (Section~\ref{sec:res-comp}) is ridge multinomial logistic regression, refitted on all the arias with known authorship, with its penalty $\hat{\lambda}_{1\mathrm{SE}}$ selected by cross-validation under the one-standard-error rule. It models the probability of each candidate composer through one linear predictor per class, whose coefficients have a direct reading: in the binary problem, an exponentiated slope gives the multiplicative change in the odds of Perez against Galuppi per standard deviation of its feature, and in the multi-class ones, the change in the ratio of a composer's probability to the geometric mean of all the class probabilities (Section~\ref{sec:logreg}). Ridge regularisation admits a simple asymptotic inference (Section~\ref{sec:app-inference}), which gives $95\pct$ confidence intervals for the coefficients \eqref{eq:cis}, for the probability of each candidate, built on the logit scale \eqref{eq:predci}, and for the log-odds contrast between two candidates \eqref{eq:contrastci}, whose exclusion of zero orders the two at that level. As hundreds of slopes are tested at once, the stylistic markers are those selected by the Benjamini--Hochberg procedure at the $5\pct$ False Discovery Rate (FDR) \citep{BenjaminiHochberg1995}, reported with intervals widened to control the False Coverage Rate (FCR) \citep{BenjaminiYekutieli2005}. A simulation study that reproduces the three problems shows the intervals to be conservative (Section~\ref{sec:app-theory}).

\section{Results}
\label{sec:results}

\subsection{Model comparison}
\label{sec:res-comp}

The binary problem turns out to be highly separable: ridge logistic regression attains Acc $\gpAccRLRaw$, against $\gpAccAutoMLRaw$ for AutoML, $\gpAccLLRaw$ for the lasso, and $\gpAccRFRaw$ for the random forest, and no competitor improves significantly on it in either metric. Table~\ref{tab:comparison} summarises the comparisons in the three problems. In the three problems, every trained model significantly outperforms the MC baseline in Acc and in $\mathcal{F}_1$ (all $p_{M>\mathrm{MC}}$ are $\gpPMcMax$).

In the multi-class analyses AutoML and the ridge are level. In the six-class \textit{Alessandro nell'Indie} problem AutoML attains the same Acc as the ridge ($\gpAleAccAutoML$) and virtually the same $\mathcal{F}_1$ ($\gpAleFoneAutoML$ against $\gpAleFoneRL$), and the lasso and the random forest improve in neither. In the five-class \textit{Demofoonte} problem, the most imbalanced of the three, AutoML again attains the Acc of the ridge ($\gpMultiAccAutoML$) and is only nominally ahead of it in $\mathcal{F}_1$ ($\gpMultiFoneAutoML$ against $\gpMultiFoneRL$, $p$-value $\gpMultiPFoneRlAutoML$), whereas the lasso and the random forest trail it in both metrics. The model selected by the AutoML search in this problem is \gpMultiAutomlLeader{}.

Ridge (multinomial) logistic regression is the chosen model in what follows: no competitor significantly outperforms it in any of the three problems, and only this model has interpretable coefficients and class probabilities with the interval-based inference of Section~\ref{sec:methods} attached. Reassuringly, in the binary problem AutoML votes for Galuppi on the three doubtful arias (Table~\ref{tab:prediction} reports the anonymous one).

\begin{table}[!ht]
\centering
\footnotesize
\setlength{\tabcolsep}{3pt}
\caption{Model performance on the test subset of each of the three problems. For each model $M$ trained on the corresponding training subset, the accuracy (Acc), (macro) $\mathcal{F}_1$, and area under the ROC curve (AUC; binary problem only). $\mathrm{CI}(M,\mathrm{RL})$ is the percentile bootstrap $95\pct$ confidence interval for $\mathrm{Acc}(M)-\mathrm{Acc}(\mathrm{RL})$ and $p_{M>\mathrm{RL}}$ the one-sided $p$-value for $H_0\colon\mathrm{Acc}(M)=\mathrm{Acc}(\mathrm{RL})$ vs.\ $H_1\colon\mathrm{Acc}(M)>\mathrm{Acc}(\mathrm{RL})$; the last two columns are the $\mathcal{F}_1$ analogues, on the same resamples.}
\label{tab:comparison}
\begin{tabular}{l c c c c c c c}
\toprule
& & & & \multicolumn{2}{c}{Acc difference} & \multicolumn{2}{c}{$\mathcal{F}_1$ difference}\\
\cmidrule(lr){5-6}\cmidrule(lr){7-8}
Model ($M$) & Acc & $\mathcal{F}_1$ & AUC & $\mathrm{CI}(M,\mathrm{RL})$ & $p_{M>\mathrm{RL}}$ & $\mathrm{CI}(M,\mathrm{RL})$ & $p_{M>\mathrm{RL}}$\\
\midrule
\multicolumn{8}{l}{\emph{Binary: Galuppi vs.\ Perez ($K=2$, $\gpNTrain$ train and $\gpNTest$ test arias)}}\\
Ridge Logistic (RL) & \gpAccRLRaw & \gpFoneRLRaw & \gpAucRLRaw & --- & --- & --- & ---\\
Lasso Logistic (LL) & \gpAccLLRaw & \gpFoneLLRaw & \gpAucLLRaw & \ci{\gpCiRlLLRaw} & $\gpPRlLLRaw$ & \ci{\gpCiFoneRlLLRaw} & $\gpPFoneRlLLRaw$\\
Random Forest (RF) & \gpAccRFRaw & \gpFoneRFRaw & \gpAucRFRaw & \ci{\gpCiRlRFRaw} & $\gpPRlRFRaw$ & \ci{\gpCiFoneRlRFRaw} & $\gpPFoneRlRFRaw$\\
AutoML & \gpAccAutoMLRaw & \gpFoneAutoMLRaw & \gpAucAutoMLRaw & \ci{\gpCiRlAutoMLRaw} & $\gpPRlAutoMLRaw$ & \ci{\gpCiFoneRlAutoMLRaw} & $\gpPFoneRlAutoMLRaw$\\
Majority Class (MC) & \gpAccMC & \gpFoneMC & \gpAucMC & \ci{\gpCiRlMC} & $\gpPRlMC$ & \ci{\gpCiFoneRlMC} & $\gpPFoneRlMC$\\
\midrule
\multicolumn{8}{l}{\emph{\textit{Alessandro nell'Indie} ($K=6$, $\gpAleNTrain$ train and $\gpAleNTest$ test arias)}}\\
Ridge Logistic (RL) & \gpAleAccRL & \gpAleFoneRL & --- & --- & --- & --- & ---\\
Lasso Logistic (LL) & \gpAleAccLL & \gpAleFoneLL & --- & \ci{\gpAleCiRlLL} & $\gpAlePRlLL$ & \ci{\gpAleCiFoneRlLL} & $\gpAlePFoneRlLL$\\
Random Forest (RF) & \gpAleAccRF & \gpAleFoneRF & --- & \ci{\gpAleCiRlRF} & $\gpAlePRlRF$ & \ci{\gpAleCiFoneRlRF} & $\gpAlePFoneRlRF$\\
AutoML & \gpAleAccAutoML & \gpAleFoneAutoML & --- & \ci{\gpAleCiRlAutoML} & $\gpAlePRlAutoML$ & \ci{\gpAleCiFoneRlAutoML} & $\gpAlePFoneRlAutoML$\\
Majority Class (MC) & \gpAleAccMC & \gpAleFoneMC & --- & \ci{\gpAleCiRlMC} & $\gpAlePRlMC$ & \ci{\gpAleCiFoneRlMC} & $\gpAlePFoneRlMC$\\
\midrule
\multicolumn{8}{l}{\emph{\textit{Demofoonte} ($K=5$, $\gpMultiNTrain$ train and $\gpMultiNTest$ test arias)}}\\
Ridge Logistic (RL) & \gpMultiAccRL & \gpMultiFoneRL & --- & --- & --- & --- & ---\\
Lasso Logistic (LL) & \gpMultiAccLL & \gpMultiFoneLL & --- & \ci{\gpMultiCiRlLL} & $\gpMultiPRlLL$ & \ci{\gpMultiCiFoneRlLL} & $\gpMultiPFoneRlLL$\\
Random Forest (RF) & \gpMultiAccRF & \gpMultiFoneRF & --- & \ci{\gpMultiCiRlRF} & $\gpMultiPRlRF$ & \ci{\gpMultiCiFoneRlRF} & $\gpMultiPFoneRlRF$\\
AutoML & \gpMultiAccAutoML & \gpMultiFoneAutoML & --- & \ci{\gpMultiCiRlAutoML} & $\gpMultiPRlAutoML$ & \ci{\gpMultiCiFoneRlAutoML} & $\gpMultiPFoneRlAutoML$\\
Majority Class (MC) & \gpMultiAccMC & \gpMultiFoneMC & --- & \ci{\gpMultiCiRlMC} & $\gpMultiPRlMC$ & \ci{\gpMultiCiFoneRlMC} & $\gpMultiPFoneRlMC$\\
\bottomrule
\end{tabular}
\end{table}

\subsection{Attribution of the anonymous aria and stylistic markers of Galuppi and~Perez}
\label{sec:res-attr}
\label{sec:res-interp}

The anonymous `Non sarei sì sventurata' defines a binary problem, since its source manuscript only admits Galuppi and Perez as composers (Section~\ref{sec:usecase}). Table~\ref{tab:prediction} reports its attribution by the final RL model, refitted on the $\gpNKnown$ arias with known authorship, with the preprocessing re-estimated on the full dataset (Section~\ref{sec:statanalysis}; $p=\gpPAll$ predictors) and $\hat{\lambda}_{1\mathrm{SE}}=\gpLambdaEln$ selected by stratified $10$-fold cross-validation. The RL probability of Galuppi's authorship is accompanied by the $95\pct$ confidence interval \eqref{eq:predci}, in its exact $K=2$ form (Section~\ref{sec:app-inference}). All four models agree on Galuppi, and the interval excludes $0.5$.

Figure~\ref{fig:test_probs} places the anonymous aria among the test arias of the binary problem, all scored by the train-fitted ridge: `Non sarei sì sventurata' (predicted probability of Galuppi $\gpProbTrainNonsarei$) sits in the upper tail of the test-set range, below the mode of the Galuppi distribution but where only Galuppi's test arias lie.

The coefficients of the final model carry the stylistic content. Figure~\ref{fig:ridge_coefs} displays the $\gpNSignif$ coefficients selected at the $5\pct$ FDR, with their FCR intervals \eqref{eq:cis} at the FCR-adjusted critical value $\gpZFcr$ (Section~\ref{sec:ridinf}); without any correction, $\gpNSignifMarginal$ coefficients would be flagged at the marginal $95\pct$ level. Positive effects flag features whose increase points towards Perez's style, negative ones towards~Galuppi's.

\begin{table}[!ht]
\centering
\footnotesize
\setlength{\tabcolsep}{3.5pt}
\caption{Attribution of the anonymous aria `Non sarei sì sventurata' in the binary Galuppi vs.\ Perez problem. The current attribution and musicological hypothesis columns follow Section~\ref{sec:usecase}. The model votes are the class predictions (G $=$ Galuppi, P $=$ Perez) of the train-fitted models. The final column gives the estimated probability of Galuppi's authorship by the final ridge logistic regression fitted on all the arias with known authorship, with its $95\pct$ confidence interval.}
\label{tab:prediction}
\begin{tabular}{l c c c c c c c}
\toprule
& & & \multicolumn{4}{c}{Model votes} & Final RL\\
\cmidrule(lr){4-7}
Aria & Current attr. & Hypothesis & LL & RL & RF & AutoML & $\hat{\mathbb{P}}[\text{Galuppi}]$ ($95\pct$ CI)\\
\midrule
`Non sarei sì sventurata' & Alessandri & Galuppi or Perez & \gpVoteLlNonsarei & \gpVoteRlNonsarei & \gpVoteRfNonsarei & \gpVoteAutomlNonsarei & $\gpPBaldassareGaluppiNonsarei$ $(\gpCilowBaldassareGaluppiNonsarei, \gpCiupBaldassareGaluppiNonsarei)$\\
\bottomrule
\end{tabular}
\end{table}

\begin{figure}[!ht]
\centering
\includegraphics[width=0.9\textwidth, keepaspectratio]{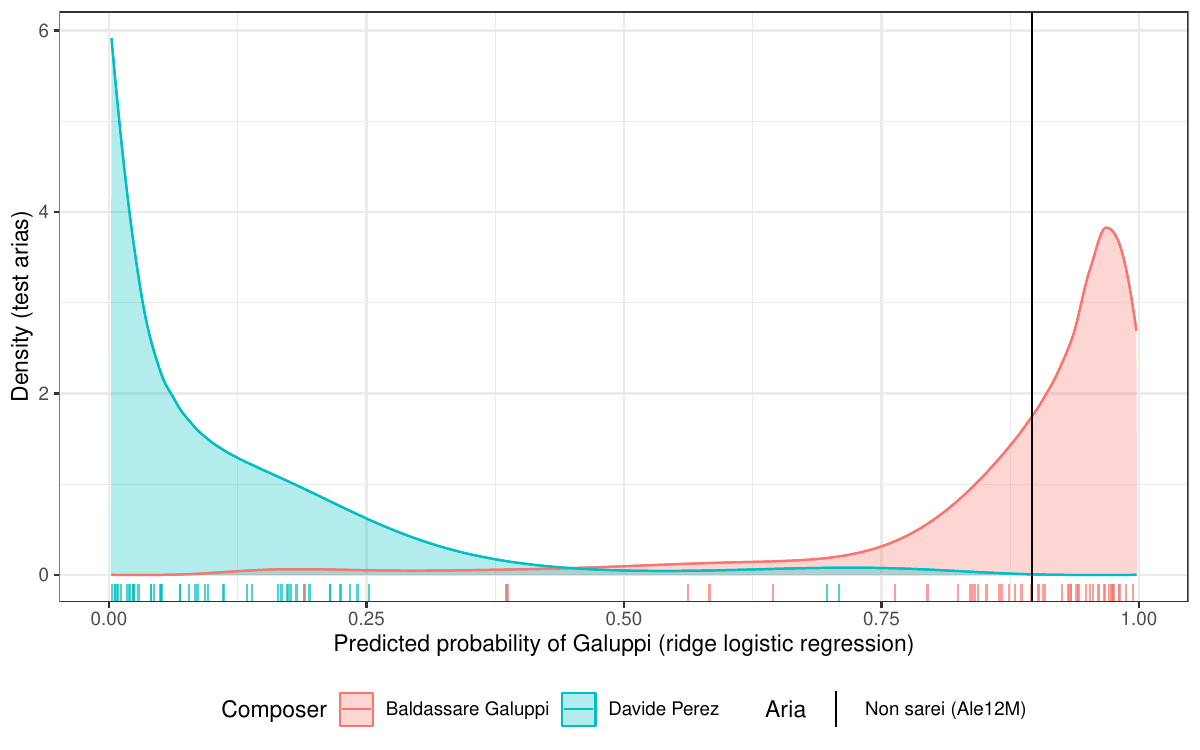}
\caption{Kernel density estimates of the probabilities of Galuppi's authorship predicted by the train-fitted ridge logistic regression for the test arias, coloured by their true composer, with a rug marking the individual arias. The densities are fitted on the probit scale, with plug-in bandwidths, using the \texttt{ks} package \citep{ks}. Each composer's density is scaled by its share of the test arias. The vertical line marks the predicted probability of the anonymous aria under the same train-fitted model.}
\label{fig:test_probs}
\end{figure}

The significant effects reach a $\gpMaxPctChange\pct$ change in the odds and fall into two families: the viola part-writing and the weight of the tonic. The violas of Perez lie higher (\texttt{SoundVa\_LowestNoteIndex}) and descend by more uniform intervals (\texttt{SoundVa\_DescendingIntervallicStd}). His arias dwell more on the tonic, with more tonic-function harmony (\texttt{Harmony\_Chords\_Grouping\_2T\_PerTime}) and a larger share of the first scale degree across the score (\texttt{Score\_Degree1\_Per\_relative}), whereas Galuppi's give more room to the sixth scale degree (\texttt{Score\_Degree6\_Per\_relative}). Perez's louder bass (\texttt{PartBs\_DynMean}) is the strongest of the traits that miss the FDR selection and are significant only at the marginal level.

Because of the filtering of correlated predictors (Section~\ref{sec:methods}), each selected marker can stand for a group of highly correlated features, listed in Section~\ref{sec:corr}.

The marginal rejections outnumber the selected ones several times over. This means that the two styles (i.e., Perez's and Galuppi's) are distinguishable by the combination of many small traits that add up, not by a few dominant markers. `Non sarei sì sventurata' is further compared against the \textit{Alessandro nell'Indie} candidates in Section~\ref{sec:res-ale}.

\begin{figure}[!ht]
\centering
\includegraphics[width=\textwidth, keepaspectratio]{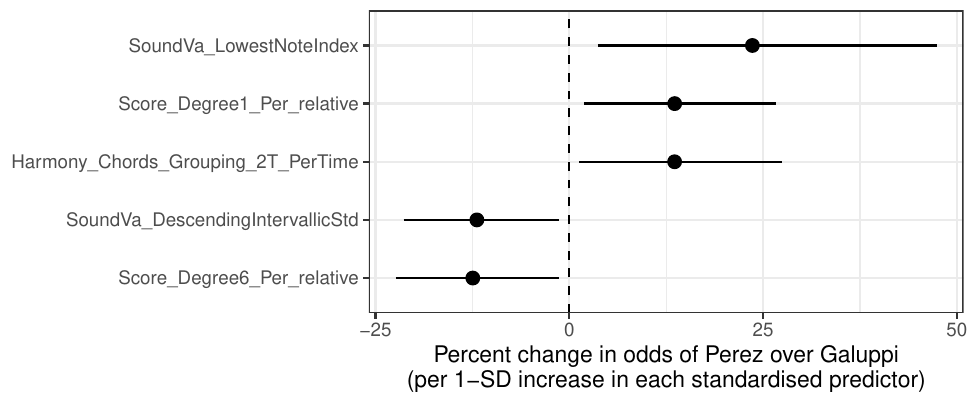}
\caption{Coefficients of the final ridge logistic regression selected at the $5\pct$ false discovery rate, with their FCR-adjusted confidence intervals \eqref{eq:cis}. Each estimated coefficient $\hat{\beta}$ is displayed as $(e^{\hat{\beta}}-1)\times 100$, the percent change in the odds of Perez (vs.\ Galuppi) associated with an increase of one standard deviation in the predictor. The FCR intervals exclude zero by construction.}
\label{fig:ridge_coefs}
\end{figure}

\subsection{The anonymous aria against a wider field}
\label{sec:res-ale}

The anonymous aria is compared here against the composers with lost \textit{Alessandro nell'Indie} settings testable in the corpus (Table~\ref{tab:candidates-ale}): Galuppi, Perez, Jommelli, Sarro, and Schiassi, plus Caballone, retained as a sixth class for a minimal null check. The multinomial ridge was fitted on the $\gpAleNKnown$ arias with known authorship ($\gpAleNTrain$ training and $\gpAleNTest$ test arias; $\gpAlePAll$ predictors and $\hat{\lambda}_{1\mathrm{SE}}=\gpAleLambdaEln$ for the final fit). Jommelli ($\gpAleRecallNiccolJommelli$), Perez ($\gpAleRecallDavidePerez$), and Galuppi ($\gpAleRecallBaldassareGaluppi$) show strong per-class recalls (the share of each composer's test arias attributed to that composer), Sarro ($\gpAleRecallDomenicoNataleSarro$) a moderate one, and Schiassi ($\gpAleRecallGaetanoMariaSchiassi$) and Caballone ($\gpAleRecallMicheleCaballone$) the weakest, Schiassi on the fewest test arias.

Table~\ref{tab:alescreen} reports the classification of the anonymous aria under the final model refitted on all $\gpAleNKnown$ arias, with the $95\pct$ confidence intervals \eqref{eq:predci} for the leading candidates. Once more, the largest probability goes to Galuppi ($\gpAlePBaldassareGaluppiNonsarei$), now followed by Jommelli ($\gpAlePNiccolJommelliNonsarei$), whereas Perez receives just $\gpAlePDavidePerezNonsarei$, and Sarro ($\gpAlePDomenicoNataleSarroNonsarei$), the Caballone control ($\gpAlePMicheleCaballoneNonsarei$), and Schiassi ($\gpAlePGaetanoMariaSchiassiNonsarei$) even less. The intervals are wide due to their conservative nature (Section~\ref{sec:app-theory}). In particular, the Galuppi--Jommelli log-odds contrast \eqref{eq:contrastci}, $\gpAleLoGaluppiJommelliNonsarei$ $(\gpAleLoCilowGaluppiJommelliNonsarei, \gpAleLoCiupGaluppiJommelliNonsarei)$, does not exclude zero (probability difference $\gpAleDiffGaluppiJommelliNonsarei$), and the ordering below Galuppi is not statistically firm.

\begin{table}[!ht]
\centering
\scriptsize
\setlength{\tabcolsep}{3.5pt}
\caption{Screening of the anonymous aria among the five composers with lost \textit{Alessandro nell'Indie} settings testable in the corpus, plus Caballone as a source-excluded control, by the multinomial ridge logistic regression fitted on all the arias with known authorship. Parenthetical rows give the $95\pct$ confidence intervals \eqref{eq:predci} for the three leading candidates.}
\label{tab:alescreen}
\begin{tabular}{l c c c c c c}
\toprule
Aria & Galuppi & Perez & Jommelli & Sarro & Caballone & Schiassi\\
\midrule
`Non sarei sì sventurata' & $\gpAlePBaldassareGaluppiNonsarei$ & $\gpAlePDavidePerezNonsarei$ & $\gpAlePNiccolJommelliNonsarei$ & $\gpAlePDomenicoNataleSarroNonsarei$ & $\gpAlePMicheleCaballoneNonsarei$ & $\gpAlePGaetanoMariaSchiassiNonsarei$\\
& $(\gpAleCilowBaldassareGaluppiNonsarei, \gpAleCiupBaldassareGaluppiNonsarei)$ & $(\gpAleCilowDavidePerezNonsarei, \gpAleCiupDavidePerezNonsarei)$ & $(\gpAleCilowNiccolJommelliNonsarei, \gpAleCiupNiccolJommelliNonsarei)$ & & &\\
\bottomrule
\end{tabular}
\end{table}

The final six-class fit selects $\gpAleNSignif$ markers at the $5\pct$ FDR ($\gpAleNSignifMarginal$ at the marginal $95\pct$ level; Figure~\ref{fig:multi_coefs}, top). Two of them repeat the binary picture for Perez: his violas lie higher, and his arias give less room to the sixth scale degree. The other three concern the mediant, the third scale degree, whose share Galuppi raises in the bass and in the violas and Jommelli lowers in the bass.

\begin{figure}[!ht]
\centering
\includegraphics[width=\textwidth, keepaspectratio]{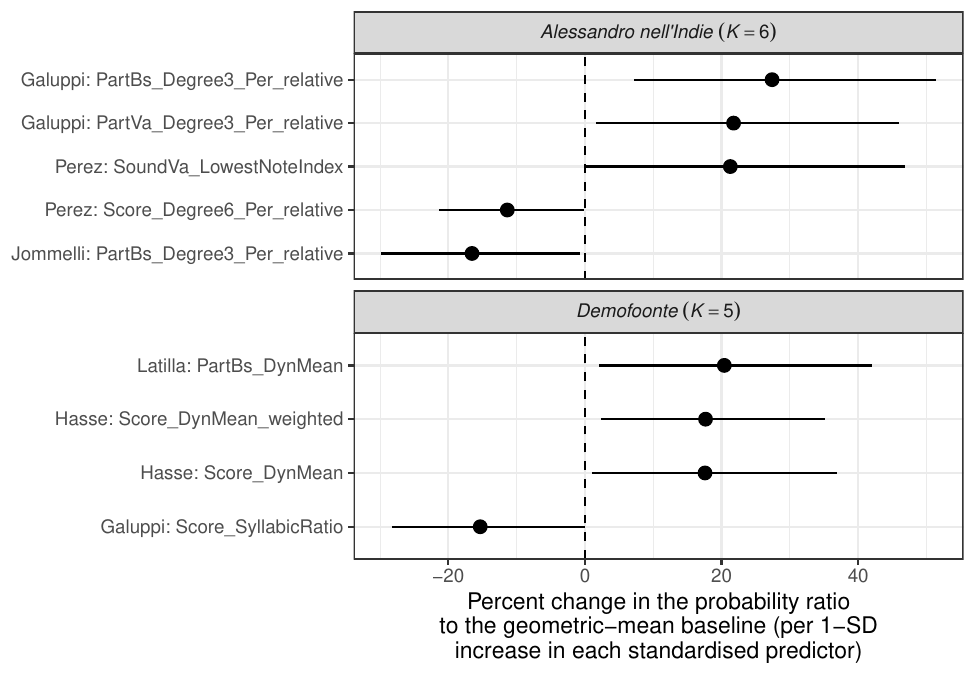}
\caption{Coefficients of the final multinomial ridge logistic regressions selected at the $5\pct$ FDR, with their FCR-adjusted confidence intervals \eqref{eq:cis}: the six-class \textit{Alessandro nell'Indie} model (top) and the five-class \textit{Demofoonte} model (bottom). Each row gives a composer $k$ and a predictor $j$. As the $K$ slopes of each predictor sum to zero, each estimated coefficient $\hat{\beta}$ is displayed as $(e^{\hat{\beta}}-1)\times 100$, the percent change in the ratio of the probability of composer $k$ to the geometric mean of the $K$ class probabilities associated with an increase of one standard deviation in the predictor. The FCR intervals exclude zero by construction.}
\label{fig:multi_coefs}
\end{figure}

\subsection{Attribution of the \emph{Demofoonte} arias}
\label{sec:res-multi}

The two doubtful \textit{Demofoonte} arias, `Sperai vicino il lido' and `Tu sai chi son; tu sai', pose a multi-class problem over Galuppi and the candidates of Table~\ref{tab:candidates}, four of whom are testable in the corpus, giving $K=5$. The multinomial ridge logistic regression of Section~\ref{sec:methods} was fitted on the $\gpMultiNKnown$ arias by the five candidates ($\gpMultiNTrain$ training and $\gpMultiNTest$ test arias; $\gpMultiPAll$ predictors and $\hat{\lambda}_{1\mathrm{SE}}=\gpMultiLambdaEln$ for the final fit).

This is the problem in which the ridge performs worst (Section~\ref{sec:res-comp}). With three classes of at most $\gpMultiNLatilla$ arias, the train-fitted ridge is heavily penalised ($\hat{\lambda}_{1\mathrm{SE}}=\gpMultiLambdaElnTrain$), prioritising stability over performance (Section~\ref{sec:logreg}). The per-class recalls are strong for Hasse ($\gpMultiRecallJohannAdolphHasse$), Galuppi ($\gpMultiRecallBaldassareGaluppi$), and Mele ($\gpMultiRecallGiovanniBattistaMele$), and weak for Bach ($\gpMultiRecallJohannChristianBach$) and Latilla ($\gpMultiRecallGaetanoLatilla$), whose misread arias go mostly to Galuppi or~Hasse.

Table~\ref{tab:multiclass} reports the class-probability distribution of the two \textit{Demofoonte} arias under the final model refitted on all the arias with known authorship, with the $95\pct$ confidence intervals \eqref{eq:predci} for the leading candidates. For `Sperai vicino il lido', Galuppi is the most probable composer ($\gpMultiPBaldassareGaluppiSperai$), followed by Latilla ($\gpMultiPGaetanoLatillaSperai$). Latilla's probability is small as a point estimate, but it is estimated with much uncertainty: its interval reaches up to $\gpMultiCiupGaetanoLatillaSperai$, and the Galuppi--Latilla log-odds contrast \eqref{eq:contrastci}, $\gpMultiLoGaluppiLatillaSperai$ $(\gpMultiLoCilowGaluppiLatillaSperai, \gpMultiLoCiupGaluppiLatillaSperai)$, contains zero (probability difference $\gpMultiDiffGaluppiLatillaSperai$). The contrasts with Hasse, Mele, and Bach all exclude zero. For `Tu sai chi son; tu sai', Galuppi dominates ($\gpMultiPBaldassareGaluppiTusai$), with no alternative above $0.05$, and all four contrasts exclude zero; the closest is again Latilla's ($\gpMultiLoGaluppiLatillaTusai$, interval $(\gpMultiLoCilowGaluppiLatillaTusai, \gpMultiLoCiupGaluppiLatillaTusai)$).

\begin{table}[!ht]
\centering
\scriptsize
\setlength{\tabcolsep}{3.5pt}
\caption{Attribution of the two doubtful \textit{Demofoonte} arias among the five candidate composers, by the multinomial ridge logistic regression fitted on all the arias with known authorship. Rows in parentheses contain the $95\pct$ confidence intervals \eqref{eq:predci} of the leading candidates of each aria, built as the binary interval of Table~\ref{tab:prediction}.}
\label{tab:multiclass}
\begin{tabular}{l c c c c c}
\toprule
Aria & Galuppi & Hasse & Bach & Mele & Latilla\\
\midrule
`Sperai vicino il lido' & $\gpMultiPBaldassareGaluppiSperai$ & $\gpMultiPJohannAdolphHasseSperai$ & $\gpMultiPJohannChristianBachSperai$ & $\gpMultiPGiovanniBattistaMeleSperai$ & $\gpMultiPGaetanoLatillaSperai$\\
& $(\gpMultiCilowBaldassareGaluppiSperai, \gpMultiCiupBaldassareGaluppiSperai)$ & & & & $(\gpMultiCilowGaetanoLatillaSperai, \gpMultiCiupGaetanoLatillaSperai)$\\
`Tu sai chi son; tu sai' & $\gpMultiPBaldassareGaluppiTusai$ & $\gpMultiPJohannAdolphHasseTusai$ & $\gpMultiPJohannChristianBachTusai$ & $\gpMultiPGiovanniBattistaMeleTusai$ & $\gpMultiPGaetanoLatillaTusai$\\
& $(\gpMultiCilowBaldassareGaluppiTusai, \gpMultiCiupBaldassareGaluppiTusai)$ & & & &\\
\bottomrule
\end{tabular}
\end{table}

The final refit also delivers coefficient intervals: over its $5\times\gpMultiPAll$ slopes, $\gpMultiNSignif$ markers are selected at the $5\pct$ FDR ($\gpMultiNSignifMarginal$ at the marginal $95\pct$ level; Figure~\ref{fig:multi_coefs}, bottom). Three of the four concern the dynamics: the louder dynamic level of Hasse's arias, weighted by the duration of each marking (\texttt{Score\_DynMean\_weighted}) and unweighted (\texttt{Score\_DynMean}), and Latilla's louder bass (\texttt{PartBs\_DynMean}), which also sets Perez apart from Galuppi in the binary problem, though only at the marginal level. The fourth is Galuppi's more syllabic vocal writing (\texttt{Score\_SyllabicRatio}; Section~\ref{sec:disc-style}). As in the binary problem, the dynamic markers can stand for groups of correlated features (Section~\ref{sec:corr}).

Figure~\ref{fig:multi_probs} places each doubtful aria among the test arias, all scored by the train-fitted ridges, as Figure~\ref{fig:test_probs} does for the binary problem. In the \textit{Alessandro nell'Indie} analysis, the anonymous aria ($\gpAleProbTrainNonsarei$) falls in a region dominated by Galuppi's test arias. In the \textit{Demofoonte} analysis, both `Sperai vicino il lido' ($\gpMultiProbTrainSperai$) and `Tu sai chi son; tu sai' ($\gpMultiProbTrainTusai$) fall in the upper region of the test-set range, where Galuppi's test arias dominate.

\begin{figure}[!ht]
\centering
\includegraphics[width=0.95\textwidth, keepaspectratio]{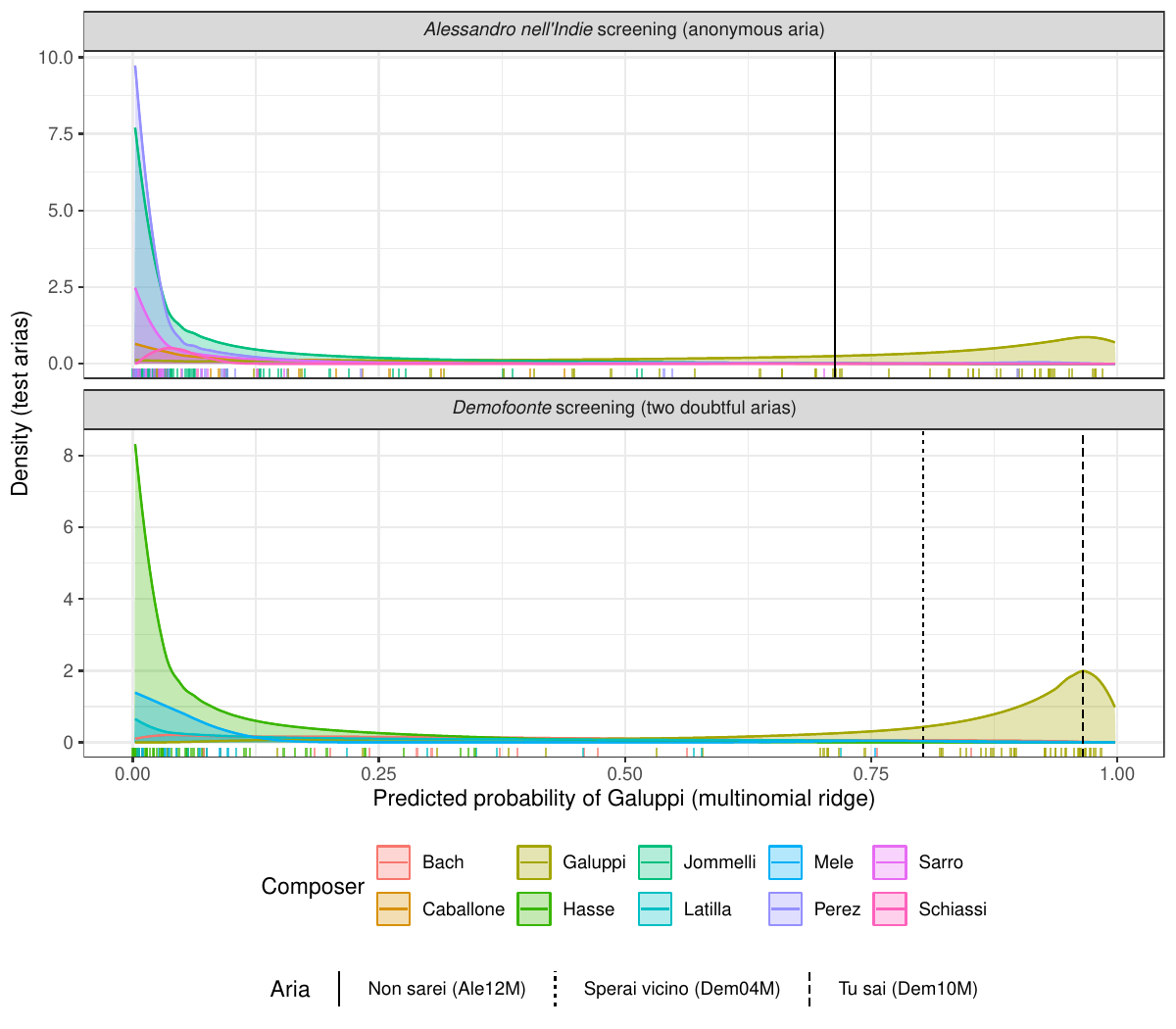}
\caption{Kernel density estimates of the probability of Galuppi predicted by the train-fitted multinomial ridges for their test arias, coloured by true composer and computed as in Figure~\ref{fig:test_probs}, within each analysis: the six-class \textit{Alessandro nell'Indie} model (top) and the five-class \textit{Demofoonte} model (bottom). The vertical lines mark the corresponding probabilities of the doubtful arias under the same train-fitted models.}
\label{fig:multi_probs}
\end{figure}

\section{Discussion}
\label{sec:disc}

We find Galuppi ahead in all three arias, the three cases differing only in the width of the intervals.

\subsection{Attribution of the three arias}
\label{sec:disc-attr}

`Non sarei sì sventurata' comes out as Galuppi's, with 1738 the likely date of composition or premiere. The final model puts his authorship at $\gpPBaldassareGaluppiNonsarei$ (Table~\ref{tab:prediction}), and the other three classifiers agree. The result confirms our musicological hypothesis (Section~\ref{sec:usecase}). Set against the other composers who took up \textit{Alessandro nell'Indie} in those years (Section~\ref{sec:res-ale}), two of whom have pre-1740 arias in the corpus, Galuppi still leads ($\gpAlePBaldassareGaluppiNonsarei$), and Perez falls to a distant third ($\gpAlePDavidePerezNonsarei$).

For the two \textit{Demofoonte} arias, the multi-class analysis does not support the doubts about their authorship raised in Section~\ref{sec:usecase}: Galuppi comes first for both (Table~\ref{tab:multiclass}), and for `Tu sai chi son; tu sai' the intervals separate him from every other candidate, including Hasse. The exception is Latilla for `Sperai vicino il lido', whom the (conservative) intervals cannot rule out.

Latilla is the only candidate with a documented setting of this very text, the `Sperai vicino il lido' he composed for the Naples 1750 production of Hasse's \textit{Demofoonte} (Section~\ref{sec:usecase}), and some spread of probability across composers of one school is to be expected. Contemporaries heard these composers as one school. Reviewing the 1759 London \textit{pasticcio} \textit{Vologeso}, assembled from music by Perez, Jommelli, and Cocchi, the music historian Charles Burney judged one of Jommelli's arias `so much in Perez's style, that it is manifest that both were of the same school' \citep[p.~48]{jackson1967perez}; Jean-Jacques Rousseau named `a Porpora, a Galuppi, a Cocchi, a Jommelli, a Perez, a Terradellas' in one breath, and Burney and the astronomer Jérôme de Lalande listed Galuppi and Perez side by side among the age's masters \citep[pp.~39, 285]{jackson1967perez}. The stylistic divergences that motivated the musicological suspicion may reflect Galuppi exploring new compositional paths as the mid-century approached. The difficulty is intrinsic to composer attribution in a period in which compositional styles were relatively homogeneous, especially as regards harmonic language.

\subsection{Galuppi's stylistic markers}
\label{sec:disc-style}

What, then, makes an aria Galuppi's? Against Perez, the viola part-writing and the weight of the tonic, set against the room that Galuppi gives to the sixth scale degree (Figure~\ref{fig:ridge_coefs}); against Hasse and Latilla, the dynamics, Galuppi's arias being the softer; and against Hasse, Latilla, and Mele, a more syllabic vocal writing (Figure~\ref{fig:multi_coefs}), Bach's arias being more syllabic still.

In the string writing, Galuppi lets his violas descend far and freely. The register of their lowest sounding note (\texttt{SoundVa\_LowestNoteIndex}) is the largest binary marker. Perez's violas stay comparatively high. The variability of the instrument's descending intervals (\texttt{SoundVa\_DescendingIntervallicStd}) points the same way. In Galuppi those descending intervals vary in size, as stepwise descents alternate with wide leaps. Perez's violas descend in more uniform steps. The proportion of descending octaves in the viola is closely tied to that variability (Section~\ref{sec:corr}): the arias whose violas fall by an octave are largely those whose descending intervals vary most in size. In sum, Galuppi's violas, once independent of the bass, descend further than Perez's, at times even moving downwards against an ascending bass.

Tonally speaking, Perez dwells more on the tonic. His arias give more of their harmony to the tonic function (\texttt{Harmony\_Chords\_Grouping\_2T\_PerTime}), and his lines a larger share to the first scale degree (\texttt{Score\_Degree1\_Per\_relative}), whereas Galuppi's give more room to the sixth scale degree (\texttt{Score\_Degree6\_Per\_relative}). At the marginal level, the subdominant function takes a larger share of Galuppi's harmonic annotations (\texttt{Harmony\_Chords\_Grouping\_2SD\_Per}), and the scale degrees of the individual lines follow suit: in the \textit{basso}, larger relative shares of the second, third, and sixth degrees mark Galuppi, and stronger first and fifth degrees mark Perez (\texttt{PartBs\_Degree2/3/6/1/5\_Per\_relative}), a pattern the violins repeat on the first and sixth degrees. Unless it is a passing or ornamental note, a mediant in the bass is most often the third of the tonic triad, chords rooted on that degree being rare in this repertoire, so the bass mediant tracks the tonic stated in first inversion; it is also one of the markers that the six-class model selects for Galuppi, in the bass and in the violas that double it (Section~\ref{sec:res-ale}). The scores confirm it directly (counting the inversions in the harmonic annotations; Section~\ref{sec:data}): $\gpInvGalFirstPct\pct$ of Galuppi's $\gpNTonicGal$ tonic chords stand in first inversion, against $\gpInvPerezFirstPct\pct$ of Perez's $\gpNTonicPerez$. The latter keeps his bass on the root, so his first-degree share rises accordingly. Galuppi favours the first-inversion tonic in particular, since the second inversion runs the other way ($\gpInvGalSecondPct\pct$ against $\gpInvPerezSecondPct\pct$). The two extremes of the tonic marker illustrate the difference. Galuppi's `Se resto sul lido' (\textit{Didone abbandonata}), the least tonic of his arias ($\gpExSerestoTonicPct\pct$ of the harmony, against his average of $\gpExGalTonicPct\pct$), moves around the subdominant and the minor second degree already in the A section, touching the tonic only briefly, whereas Perez's `Se mai più sarò geloso' (\textit{Alessandro nell'Indie}), the most tonic of his ($\gpExSemaiTonicPct\pct$, against $\gpExPerezTonicPct\pct$), is a short cavatina with no modulation.

The dynamics recur across the comparisons, with Galuppi always on the soft side. Latilla's strings are louder than Galuppi's (Section~\ref{sec:corr}), and so are Perez's, though only at the marginal level (Section~\ref{sec:res-interp}). Hasse's arias are louder as a whole, by both measures of the mean dynamic level of the score (Section~\ref{sec:res-multi}). In this corpus the louder arias tend to be those with oboes (Section~\ref{sec:corr}), in line with Hasse's arguably fuller wind writing. Hasse's violas, for their part, are the most independent among the \textit{Demofoonte} candidates: $\gpDblHassePct\pct$ of his viola notes double the bass, against $\gpDblGalPct\pct$ of Galuppi's and $\gpDblPerezPct\pct$ of Perez's.

Galuppi's `La face d'amore' (\textit{Didone abbandonata}) exemplifies both traits. It is the softest aria of his corpus (\texttt{Score\_DynMean\_weighted}, at $\gpExDynLaface$ on the decibel-based scale (Section~\ref{sec:methods}) against an average of $\gpExDynGal$ across his arias), and its violas double the bass in $\gpDblLafacePct\pct$ of their notes, above the composer's own average. Hasse's `Vivi superbo e regna' (\textit{Didone abbandonata}) shows the reverse pairing: loud at $\gpExDynVivisuperbo$ (against his average of $\gpExDynHasse$), with violas that follow the bass in only $\gpDblVivisuperboPct\pct$ of their notes.\nowidow[3]

Galuppi's vocal writing, finally, is more syllabic than that of Hasse, Latilla, or Mele (\texttt{Score\_SyllabicRatio}): his arias set $\gpExSyllGal$ notes to each syllable of text on average, against $\gpExSyllHasse$ in Hasse's, $\gpExSyllMele$ in Mele's, and $\gpExSyllLatilla$ in Latilla's, with only Bach's lower still ($\gpExSyllBach$). His `Perfidi già che in vita' (\textit{Demofoonte}, 1758) is the most syllabic aria of the five-composer corpus, at $\gpExSyllPerfidi$ notes per syllable, close to one note for each: its first vocal entry sets a single note to every syllable from beginning to end (Figure~\ref{fig:perfidi}). The two doubtful \textit{Demofoonte} arias stand at the \gpPctlSperaiScoreSyllabicRatio{} (`Sperai vicino il lido') and \gpPctlTusaiScoreSyllabicRatio{} (`Tu sai chi son; tu sai') percentiles of Galuppi's arias, somewhat more melismatic than most of his, yet within his range.

\begin{figure}[!ht]
\centering
\includegraphics[width=\textwidth, keepaspectratio]{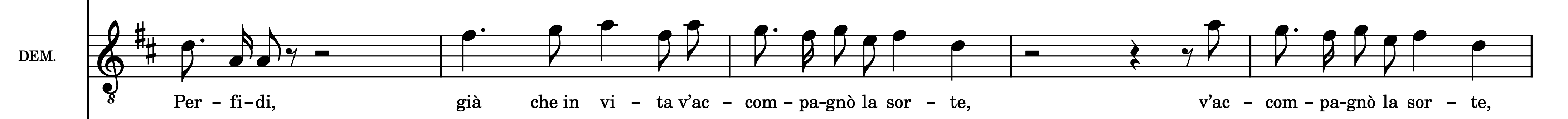}
\caption{Galuppi's `Perfidi già che in vita' (\textit{Demofoonte}, 1758), vocal part, mm.~12--16, the opening of the first vocal entry. Every syllable of the text is set to a single note.}
\label{fig:perfidi}
\end{figure}

\subsection{The doubtful arias within Galuppi's practice}
\label{sec:disc-arias}

`Tu sai chi son; tu sai' is Galuppian in its tonal balance, and its viola markers point the same way, although they say little about its composer. Its source has no viola part: the manuscript consists of four separate parts, for two violins, soprano, and \textit{basso}, with no full score, and for the engraving the violas were made to double the \textit{basso} at the octave above, as was customary at the time when no viola part was specified. The octave leaps idiomatic to a \textit{basso} part pass into the viola part, so that the aria stands at the \gpPctlTusaiSoundVaDescendingIntervallicStd{} percentile of Galuppi's arias for the variability of its violas' descending intervals, whose descents are among the widest of the corpus, and its violas' lowest sounding note sits correspondingly low, at the \gpPctlTusaiSoundVaLowestNoteIndex{} percentile. The same leaps put it at the \gpPctlTusaiScoreIntervalPDescEightPer{} percentile for the frequency of descending octaves. The opening ritornello shows this clearly (Figure~\ref{fig:tusai}). Tonally, the aria gives the tonic function less weight than most of Galuppi's arias (the \gpPctlTusaiHarmonyChordsGroupingTwoTPerTime{} percentile), and the unusual progression at mm.~43--44, vi--iii--IV--ii$^6$--I--I$^6$, circles through the subdominant side. It also gives the third degree a structural weight it rarely carries, first as the root of the iii chord and then, in the closing I$^6$, as the mediant of the tonic in the bass.

One trait nonetheless counts against this Galuppian reading of the aria: it is loud, its bass at the \gpPctlTusaiPartBsDynMean{} percentile of Galuppi's corpus, the direction of Latilla in the five-class model and, at the marginal level, of Perez in the binary one. The violas' doubling of the bass, a texture \citet[p.~252]{jackson1967perez} documents for Perez, is editorial here and counts neither way. Perez is not among the candidates here (Section~\ref{sec:res-multi}), yet the loudness of the aria shows how relying on any single trait can lead us astray.

\begin{figure}[!ht]
\centering
\includegraphics[width=\textwidth, keepaspectratio]{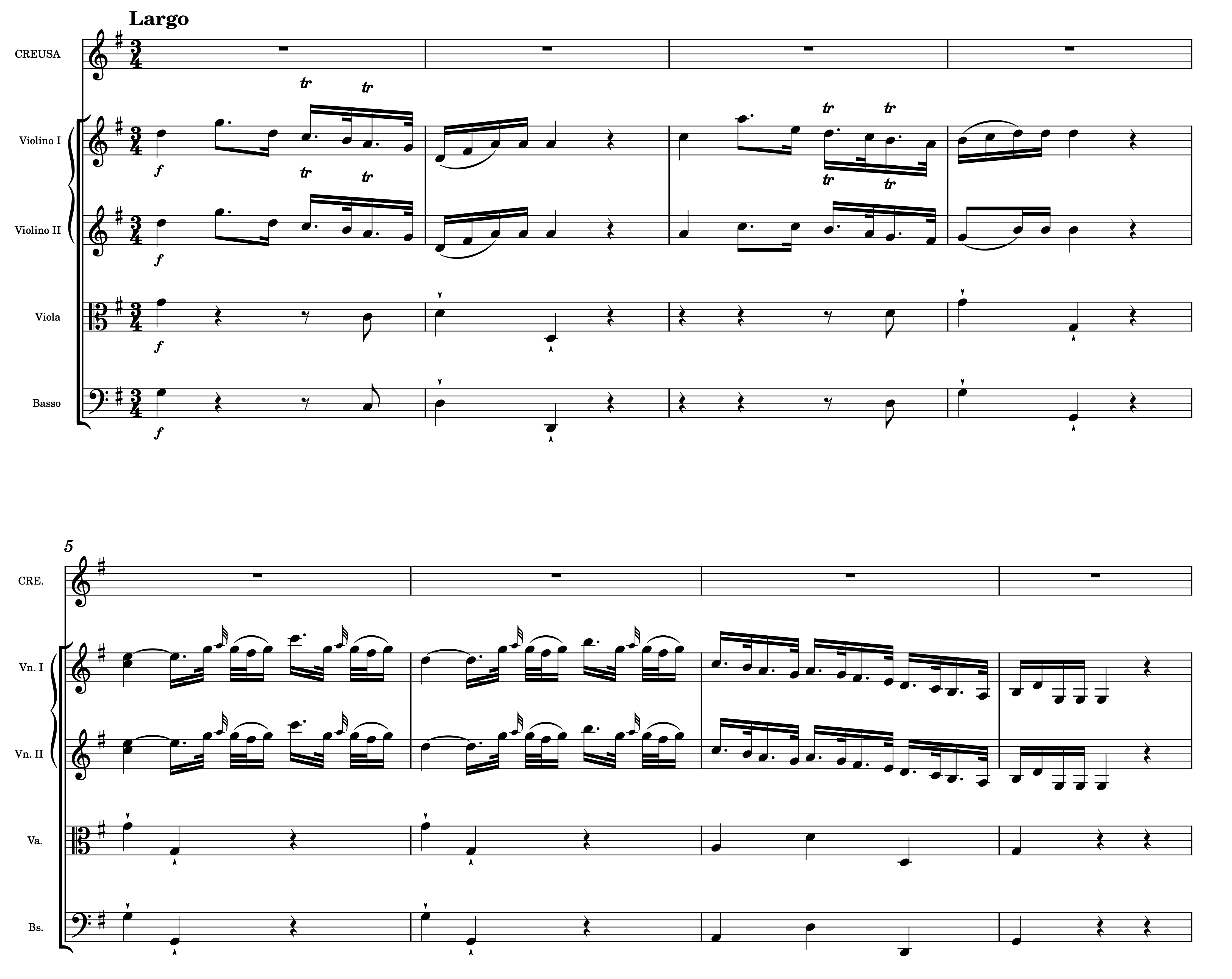}
\caption{`Tu sai chi son; tu sai' (D-Dl Mus.2973-F-10,2), mm.~1--8. The violas, absent from the source, double the bass at the octave in the edition, which carries the bass's descending octaves into the viola part.}
\label{fig:tusai}
\end{figure}

`Non sarei sì sventurata', by contrast, sits unremarkably within Galuppi's practice on most markers, as an authentic but unexceptional aria would: the lowest note of its violas, its first- and sixth-degree shares, and the loudness of its bass stand at the \gpPctlNonsareiSoundVaLowestNoteIndex{}, \gpPctlNonsareiScoreDegreeOnePerrelative{}, \gpPctlNonsareiScoreDegreeSixPerrelative{}, and \gpPctlNonsareiPartBsDynMean{} percentiles of his arias, respectively. Two markers lean towards Perez instead: its harmony gives the tonic more weight than most of Galuppi's arias (the \gpPctlNonsareiHarmonyChordsGroupingTwoTPerTime{} percentile), and its violas descend by unusually uniform intervals (the \gpPctlNonsareiSoundVaDescendingIntervallicStd{} percentile). Its score nonetheless shows several Galuppian traits, if not to an exceptional degree. The violas double the \textit{basso} line mainly in the vocal sections ($\gpDblNonsareiPct\pct$ of their notes) but run freely in the ritornellos, yet they still descend by perfect octaves, at m.~20 in contrary motion to an ascending bass (Figure~\ref{fig:nonsarei}). This is the independent writing in which, as argued above, Galuppi's violas reach their lowest. Harmonically, the return to the tonic for the \textit{dal segno} after the B section is effected through an emphasis on the minor supertonic, and in almost every cadence the subdominant function is stated by two successive chords before the dominant, in line with the larger subdominant share that marks Galuppi at the marginal level.

\begin{figure}[!ht]
\centering
\includegraphics[width=\textwidth, keepaspectratio]{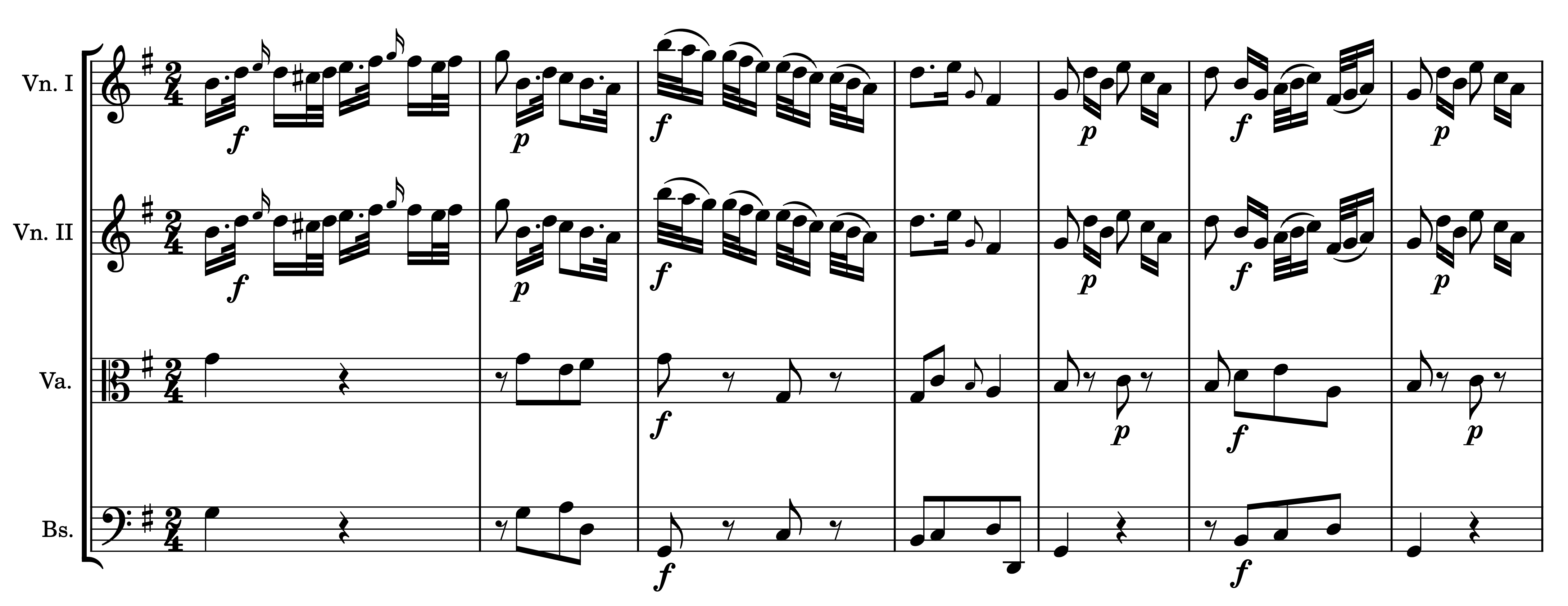}
\caption{`Non sarei sì sventurata' (F-Pn AB O-156), mm.~18--24. A Galuppian trait: the violas descend by a perfect octave, at m.~20 against an ascending bass rather than doubling it.}
\label{fig:nonsarei}
\end{figure}

The two \textit{Demofoonte} arias, however, lean towards the loud side of Galuppi's practice---the very dimension that pulls towards Hasse and Latilla---and in `Sperai vicino il lido' the divergence is at its sharpest: by weighted mean dynamics this aria sits at the \gpPctlSperaiScoreDynMeanweighted{} percentile of Galuppi's arias, with only two of his being louder. The orchestra reaches \textit{fortissimo} on several occasions, and the score even carries \textit{mezzo-forte} markings, both rare in this repertoire; the \textit{mezzo-forte} at m.~34, for instance, is followed by a \textit{forte} in the next bar (Figure~\ref{fig:sperai}). The string writing of the aria, in turn, cannot weigh either way: as its source has no viola part, its viola markers, at the \gpPctlSperaiSoundVaDescendingIntervallicStd{} percentile of Galuppi's corpus for the variability of the descending intervals and at the \gpPctlSperaiSoundVaLowestNoteIndex{} for the lowest sounding note, describe the bass line and the edition rather than the composer (Figure~\ref{fig:sperai}). Its tonal balance, for its part, leans towards Perez's, its harmony giving the tonic more weight than nearly all of Galuppi's arias (the \gpPctlSperaiHarmonyChordsGroupingTwoTPerTime{} percentile). Without the evidence of the violas, and with dynamics and a tonal balance unlike his, the attribution of the aria to Galuppi is correspondingly weaker. Even the dynamic anomaly has a precedent within Galuppi: his own 1758 setting of the very same text is also louder than three quarters of his arias, so the doubtful aria's dynamics are less foreign to him than the extreme percentile suggests.

\begin{figure}[!ht]
\centering
\includegraphics[width=\textwidth, keepaspectratio]{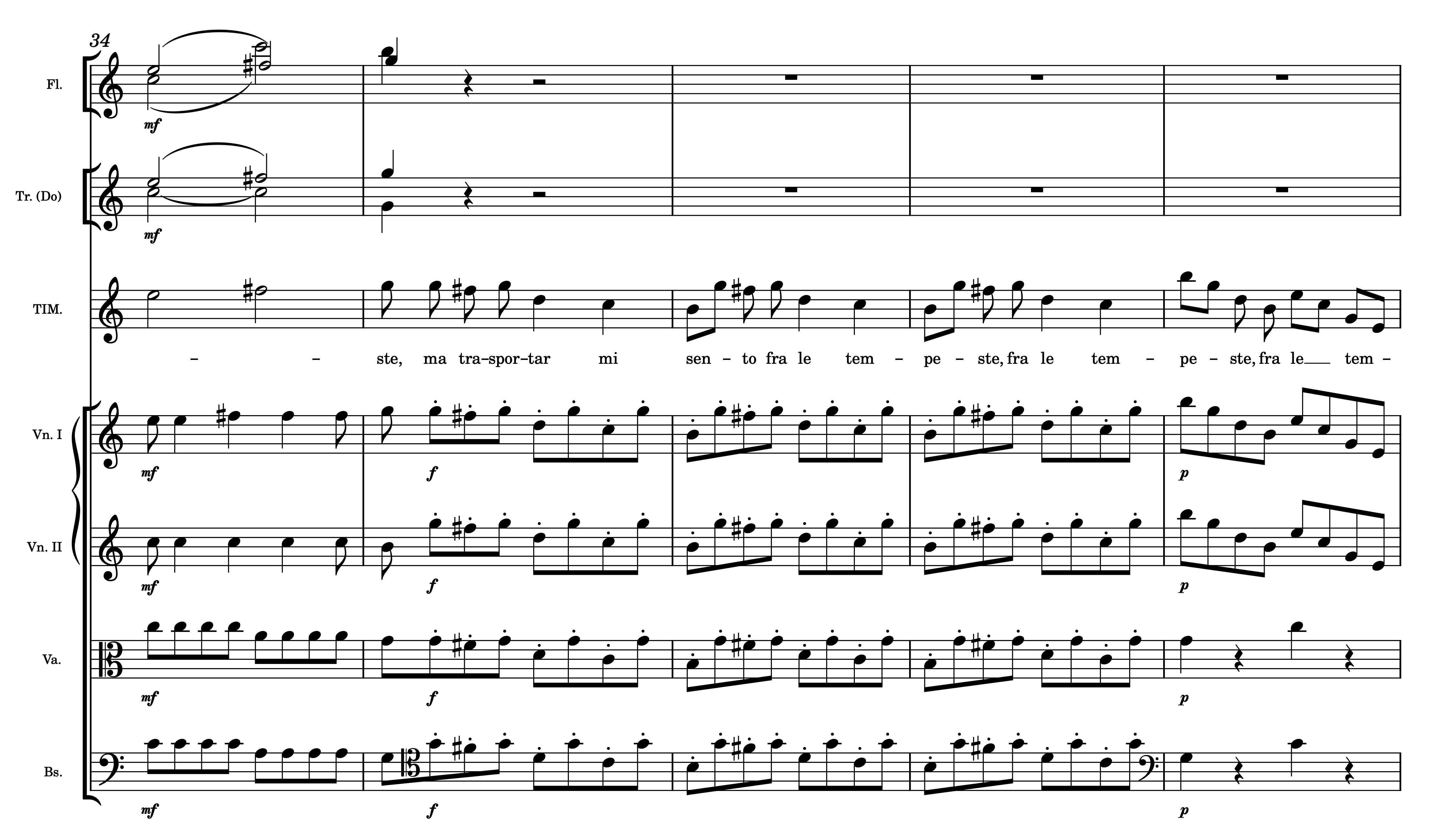}
\caption{`Sperai vicino il lido' (D-Dl Mus.2973-F-10,1), mm.~34--38, with a \textit{mezzo-forte} marking (m.~34), rare in this repertoire, followed by a \textit{forte}. The source has no viola part; the edition has the violas double the bass at the octave throughout the aria, except in this passage, where they hold their octave while the bass leaps above them.}
\label{fig:sperai}
\end{figure}

The dynamics of these two arias must be read with care. First, the notation of the time did not capture dynamics in all their detail, and thus the markings cannot be read as a ground truth for performance practice. Second, both arias survive only in a later Dresden aria collection (Section~\ref{sec:usecase}), so their dynamic indications may have been superimposed on originals that lacked them, whether by a copyist or for a later production. Third, Dresden was Hasse's court, so the habits of its copyists and/or the practice of its orchestra may have pushed the dynamics of these arias towards his for reasons that have nothing to do with who wrote them.

Moreover, both \textit{Demofoonte} arias presumably belong to the Madrid 1749 production, which is credited jointly to Galuppi and Mele (Section~\ref{sec:usecase}). The joint credit of the production would explain the departures of `Sperai vicino il lido' in dynamics and tonal balance, yet the five-class model gives Mele almost nothing for either aria ($\gpMultiPGiovanniBattistaMeleSperai$ for `Sperai vicino il lido', and less still for `Tu sai chi son; tu sai'), and both contrasts with Galuppi exclude zero. As most of Mele's arias in the corpus come from Madrid in 1747 or from 1744 (Section~\ref{sec:methods}), the model knows him in the years, and partly in the milieu, of the doubtful arias, and it recovers his class well (recall $\gpMultiRecallGiovanniBattistaMele$). The loud dynamics of `Sperai vicino il lido' point rather to Latilla, or to the Dresden copying discussed above.

\subsection{Methodological scope and limitations}
\label{sec:disc-limits}

On the methodological side, the benchmarks, none significantly better (Section~\ref{sec:res-comp}), cannot give what the pipeline gives: coefficient and class-probability intervals with an explicit inferential meaning.

Some limitations apply. The probabilities are conditional on the author being among the modelled candidates. In our case, two of the six \textit{Demofoonte} alternatives and six of the composers with lost \textit{Alessandro nell'Indie} settings stayed untestable (Section~\ref{sec:usecase}). Latilla, Bach, Schiassi, and Caballone are recovered by the models only in part, and the Latilla and Mele classes concentrate in a few productions (Section~\ref{sec:methods}), so composer and production cannot be fully told apart for them. Finally, the viola features of the arias whose sources specify no viola part are editorial (Section~\ref{sec:methods}), too few to drive the viola markers of the binary model; the six-class model rests on more such arias, mostly Jommelli's and Caballone's.

\section{Conclusion}
\label{sec:conc}

We have addressed the authorship of three Metastasian arias, combining musicological source work with statistical modelling of a curated corpus. Based on our predictions, we propose attributing the anonymous `Non sarei sì sventurata' to the Italian composer Baldassare Galuppi. The proposal is corroborated by the comparison against the composers whose \textit{Alessandro nell'Indie} settings of the period are lost. For the two \textit{Demofoonte} arias, the statistical evidence does not support the doubts about Galuppi's authorship: Galuppi is the most probable author of both---most strongly for `Tu sai chi son; tu sai', and with Gaetano Latilla as the only alternative that the (conservative) intervals cannot exclude for `Sperai vicino il lido'. Attribution in this repertoire is thus best expressed through probabilities with uncertainty intervals, in line with \citet{Simonetta}.

The models are also interpretable as regards what drives their attributions. Galuppi's style is separable from those of his contemporaries through the accumulation of many individually moderate traits rather than through a few, determinant features. This is why single-aria attribution is hard. This nuances the notion that opera composition in the first half of the eighteenth century was homogeneous. Our work thereby serves as a use-case for applying modern statistical and machine-learning techniques to resolving attribution debates about cultural artefacts.

\section*{Data availability statement}

The analysis code and the feature datasets from which the analysis is conducted are available at the repository \url{https://github.com/DIDONEproject/galuppi}, together with the title, opera, and manuscript or printed source of every aria of the corpus. The documentation of the features and of the software used to extract them is available at \url{https://musif.didone.eu}.

\section*{Supplementary material}

The Supplementary material describes the data collection and preparation (Section~\ref{sec:data}) and the statistical methods (Sections~\ref{sec:statanalysis}--\ref{sec:modcomp}), derives the asymptotic inference for the ridge regression (Section~\ref{sec:app-inference}), evaluates its coverage by simulation (Section~\ref{sec:app-theory}), and lists the correlated features behind the stylistic markers (Section~\ref{sec:corr}).

\section*{Acknowledgments}

This work is a result of the Didone Project, which has received funding from the European Research Council (ERC) under the European Union's Horizon 2020 research and innovation programme, Grant agreement No.~788986. Support by Martín Serrano and Carlos Vaquero in the data processing is acknowledged. Discussions with Federico Simonetta at early versions of this project are also~acknowledged.

\section*{Declaration of generative AI use}

During the preparation of this work, the authors used AI-assisted tools (Claude Code, Anthropic) to support code development, literature checking, and manuscript editing. All outputs were reviewed and edited by the authors, who take full responsibility for the content of the publication.


\fi

\ifsupplement

\makesupplementtitle

\begin{abstract}
  This document details the data preparation (Section~\ref{sec:data}) and the statistical methods (Sections~\ref{sec:statanalysis}--\ref{sec:modcomp}) summarised in Section~\ref{sec:methods} of the main text, derives the asymptotic inference (Section~\ref{sec:app-inference}), and evaluates its coverage by simulation (Section~\ref{sec:app-theory}). Section~\ref{sec:corr} lists the correlated features behind the stylistic markers of the main text. Sections, tables, figures, and equations numbered without the prefix S refer to the main text.
\end{abstract}
\printkeywords

\setcounter{section}{0}
\setcounter{equation}{0}
\setcounter{table}{0}
\setcounter{figure}{0}
\renewcommand{\thesection}{S\arabic{section}}
\renewcommand{\theequation}{S\arabic{equation}}
\renewcommand{\thetable}{S\arabic{table}}
\renewcommand{\thefigure}{S\arabic{figure}}
\renewcommand{\theHsection}{S\arabic{section}}
\renewcommand{\theHequation}{S\arabic{equation}}
\renewcommand{\theHtable}{S\arabic{table}}
\renewcommand{\theHfigure}{S\arabic{figure}}

\section{Data collection and preparation}
\label{sec:data}

The three corpora summarised in Section~\ref{sec:methods} are slices of the same collection, all engraved, revised, and annotated under the process described next. Besides the productions named there, Latilla's arias come from his \textit{Olimpiade} and \textit{Zenobia}, on texts by Metastasio, his \textit{Griselda}, on a libretto by Apostolo Zeno, and his \textit{Il Gismondo}, on a text by Gennaroantonio Federico, while Mele's \textit{Angelica e Medoro} is also on a text by Metastasio. The $\gpMultiNLatillaMeleNoOpera$ arias of the two composers that the corpus ties to no opera come from one or more unidentified operas by Latilla and from two \textit{serenate a cinque voci} by Mele (1744), one celebrating the betrothal of the Spanish Infanta Maria Teresa to the Dauphin of France and the other the recovered health of `Sua Maestà Cristianissima', the King of France.\footnote{Latilla's arias are preserved in the collections D-Dl Mus.3013-F-3 and F-Pn RES VMC MS-76, and Mele's two serenatas in F-Pn VM7 51 and F-Pn VM7 50, respectively.}

In the data collection process, we first determined the manuscript source that was most plausibly used for the premiere of each opera and, therefore, the most reliable in terms of authorship. To that end, we relied on the most recent and authoritative catalogue~\citep{Metastasio|SM}. Once the source was chosen, a group of trained music engravers copied it using the Finale engraving software. The revision proceeded in several stages: first, a musicologist did a thorough revision of the most general aspects, and then an Italian librettologist checked the accuracy of the lyrics assignment. The engraver inserted those two-phase corrections and, as a final step, another musicologist/orchestra conductor, different from the first one, made as many thorough revisions as necessary, cooperating with the engraver in inserting the corrections. All the revisions involved the collation with the original sources, both the musical manuscript and the libretto used in the premiere of the musical setting at hand. The sources are general scores in the vast majority of cases. Where a source specifies no viola part, either as a part of its own or as `viola e basso' and its variants, the edition has the violas double the \textit{basso} at the octave, as was customary at the time. This concerns $\gpNNoviolaGal$ of Galuppi's arias, $\gpNNoviolaPerez$ of Perez's, $\gpNNoviolaJommelli$ of Jommelli's, and $\gpNNoviolaCaballone$ of Caballone's, none by the other composers, and both doubtful \textit{Demofoonte} arias, whose sources are separate parts for two violins, soprano, and \textit{basso}.

Upon completion of the engraving and correction phases, each aria was exported to MusicXML and MuseScore formats. While the MusicXML was left unmodified, except for adding copyright information, the MuseScore file was used by a music theorist to add harmonic annotations, following the standard presented in~\citet{neuwirth|SM} and expanded in~\citet{hentschel|SM}. Providing ground truth and expert annotations, this analysis phase also served as the third stage of engraving revisions. The tempo was recorded in the same pass, both as the indication written in the source and as a numeric value chosen on musical criteria, so the latter carries a measure of the annotator's reading. Arias whose sources give no tempo indication, $\gpNNoTempo$ of the $\gpNTotal$ arias of the binary corpus (the $\gpNKnown$ by Galuppi and Perez and the $\gpNUnknown$ doubtful ones), have no tempo features. Our method relies on triangulation as a means of data verification~\citep{triangulation|SM}, leading to high-quality transcriptions and annotations. For a complete overview of the process within the context of the Didone project, see~\citet{didone|SM}.

From these files, $4{,}372$ features were extracted using \texttt{musif}~1.4.1~\citep{llorens2023musif|SM}, which builds on \texttt{music21}~\citep{cuthbert2011feature|SM} to parse the MusicXML and MuseScore formats and consistently captures score information such as key, key signature, harmony, tempo, metre, and dynamic indications. The features were computed on each score with its repeats unfolded, so that a repeated section weighs twice, as we mainly deal with ABA (\textit{da capo}, \textit{dal segno}) structures.

\texttt{musif} features can be divided into six subsets according to the parameter that they describe. In the following description, we use the word `sound' to refer to a family of instruments, the word `part' to refer to a specific instrument part, and `score' to refer to the whole score.
\begin{enumerate}
    \item \textbf{Harmony}: the chord typology (minor/major triad, diminished, augmented, etc.), its Riemannian function---both separating (\texttt{Grouping\_2T}) and merging major and minor versions (\texttt{Grouping\_1T})---, the harmonic degree, and the specific harmonic annotation, complemented by the local key of each passage and by the harmonic rhythm, i.e., the density of harmonic annotations per measure and per beat. The first four are given as percentages of the harmonic annotations, either of their number or, for the features suffixed \texttt{PerTime}, of their total duration, each annotation being weighted by how long it lasts. Applied chords (e.g., the dominant of the dominant) are counted in categories of their own rather than under the degree of their root. The tonic inversions reported in Section~\ref{sec:disc} were counted separately from the Roman-numeral annotations of the MuseScore files, which follow the DCML standard \citep{dcmlstandards|SM}.

    \item \textbf{Rhythm}: the ratio of particular rhythmic figures (e.g., dotted or double-dotted rhythm) across the whole number of beats, the average duration of notes, and the ratio of beats in which a part is sounding, computed for each part, each sound, and the whole score.

    \item \textbf{Texture}: the relationships between the parts of the score, computed as the relative number of notes part to part, and between voice and strings.

    \item \textbf{Range and ambitus}: the lowest and highest sounding notes of each part, sound, and score, and the number of semitones between them (e.g., the lowest sounding note of the viola part, or the width of the viola range). For the vocal parts only, we also computed the register as the average distance in semitones of each note to the last note of the part---usually the tonic~degree.

    \item \textbf{Dynamics}: each dynamic marking in the transcribed MusicXML was associated with decibels using Finale, from which we computed the initial dynamics, the average dynamic level of each part and of the whole score weighted by the duration of each marking, and the overall dynamic change, referred to the total number of annotations in the piece so as to minimise the impact of the notation conventions of the time.

    \item \textbf{Melody}: the largest subset, related to the melodic development of each part, each sound, and the whole score. It centres on the intervals between successive notes, with percentages and statistics (mean, variance, kurtosis, skewness) for the interval type (augmented, diminished, major, minor, perfect, etc.), size (second, third, octave, etc.), and direction (ascending, descending), and with analogous statistics for each scale degree, referred to the local key of the passage as defined in the manual harmonic annotations. For the vocal parts, we also computed the syllabic ratio, i.e., the average number of notes per syllable of text.

\end{enumerate}

Although \texttt{musif} also allows bundling the \texttt{music21} and \texttt{jSymbolic} feature sets~\citep{simonetta_optimizing_2023|SM}, this study relies on the \texttt{musif} features alone. After discarding identifiers, metadata, and windowed or redundant variants of the same features (e.g., degree shares duplicated by their relative versions), a total of $\gpNFeaturesGpCsv$ features for the $\gpNTotal$ arias of the binary corpus entered the preprocessing described in Section~\ref{sec:statanalysis}. The list of specific features and their descriptions are given in the \texttt{musif}~documentation.

\section{Statistical analysis}
\label{sec:statanalysis}

The statistical task is aimed at the authorial attribution of the three arias of Section~\ref{sec:usecase} with models that not only predict accurately but also \textit{explain}, in terms of interpretable features, the musical aspects that differentiate compositional styles.

Overall, the statistical analysis comprises four sequential steps:
\begin{enumerate}
  \item \label{item:preproc} Preprocessing the extracted features to remove uninformative, redundant, or incomplete variables, and to complete and standardise the remaining ones;
  \item \label{item:tuning} Training and tuning a collection of linear and non-linear classifiers via stratified $10$-fold cross-validation on a training subset of the arias with known authorship;
  \item \label{item:comp} Comparing the tuned classifiers on the held-out test subset, using bootstrap confidence intervals and hypothesis tests on the differences in accuracy and macro $\mathcal{F}_1$ to select the simplest model that is not significantly outperformed;
  \item \label{item:final} Refitting the selected model on all the arias with known authorship, performing statistical inference on its coefficients to characterise the composers' styles, and predicting the authorship of the three doubtful arias.
\end{enumerate}
All the statistical analyses were carried out in R using the \texttt{tidymodels} suite \citep{tidymodels|SM} and are reproducible with the code in the Data availability statement.

Steps~\ref{item:tuning}--\ref{item:comp} rest on a single train/test split of the arias with known authorship, drawn once per problem: a split stratified by composer that allocates $70\pct$ of the arias to the training subset and $30\pct$ to the test subset (see Table~\ref{tab:comparison} for their sizes). The split is not blocked by opera, so arias of the same production can fall on both of its sides. Thus, the held-out metrics measure how well the models discriminate the composers within the corpus, not how the models would transfer to an unseen production.

The preprocessing in Step~\ref{item:preproc} was implemented with the \texttt{recipes} package and consisted of the following sequential transformations: (i) removal of near-zero-variance predictors; (ii) removal of predictors with more than $10\pct$ missing values; (iii) imputation of the remaining missing values using $10$-nearest neighbours; (iv) collapse of categorical levels with frequencies below $10\pct$ into an `other' category; (v) removal of one predictor from each pair of numerical predictors correlating more than $0.80$ in absolute value; (vi) one-hot encoding of categorical predictors, with the pooled `other' category dropped to act as the reference level where it arises; (vii) second near-zero-variance and $0.80$-correlation filters after the encoding; and (viii) a final standardisation of all retained predictors, category indicators included. The preprocessing was estimated on the training subset for Steps~\ref{item:tuning}--\ref{item:comp} and re-estimated on all the arias with known authorship for the final refit of Step~\ref{item:final}; the doubtful arias pass through the preprocessing of the model that scores them. The initial set of $\gpNFeaturesGpCsv$ features was reduced to $p=\gpPTrain$, $\gpAlePTrain$, and $\gpMultiPTrain$ predictors on the training subset for the binary, \textit{Alessandro nell'Indie}, and \textit{Demofoonte} classification problems, respectively.

The model comparison and selection (Steps~\ref{item:tuning}--\ref{item:comp}) were carried out separately, under the same protocol, for each of the three problems: the binary one, which frames the anonymous aria as Baldassare Galuppi (class $k=1$) vs.\ Davide Perez (class $k=2$) on the $\gpNKnown$ arias with known authorship by these two composers, and the two multi-class analyses of Sections~\ref{sec:res-ale} and~\ref{sec:res-multi} on the corpora of Section~\ref{sec:methods}. The candidates were three well-established methods, described in the subsequent Sections~\ref{sec:logreg}--\ref{sec:automl}: Lasso (multinomial) Logistic regression (LL) and Ridge (multinomial) Logistic regression (RL) \citep[see, e.g.,][Sections~3.2, 3.3, and 3.7]{Hastie2015|SM}, Random Forest (RF) \citep{breiman2001random|SM}, and the AutoML approach \citep{LeDell2020|SM}. The Majority Class (MC) was also added as a baseline. The models were compared with the metrics and bootstrap tests of Section~\ref{sec:modcomp}.

\section{Multinomial logistic regression with regularisation and inference}
\label{sec:logreg}

The attribution problems of Section~\ref{sec:statanalysis} are instances of $K$-class classification, with $K=2$ (Galuppi vs.\ Perez, for the anonymous aria), $K=6$ (the same aria against the composers of \textit{Alessandro nell'Indie}), and $K=5$ (the candidate composers of the \textit{Demofoonte} arias). We therefore present multinomial logistic regression, of which binary logistic regression is the particular case $K=2$.

The model expresses the conditional probability of each class $k=1,\ldots,K$, $\pi_k(\boldsymbol{x}):=\mathbb{P}[Y=k\mid \boldsymbol{X}=\boldsymbol{x}]$, through the softmax transformation of $K$ linear predictors,
\begin{align}
    \pi_k(\boldsymbol{x};\boldsymbol{\beta}):=\frac{\exp(\eta_k(\boldsymbol{x}))}{\sum_{k'=1}^K\exp(\eta_{k'}(\boldsymbol{x}))},\quad \eta_k(\boldsymbol{x}):=\beta_{0,k}+\boldsymbol{x}^\top\boldsymbol{\beta}_{-1,k}=\tilde{\boldsymbol{x}}^\top\boldsymbol{\beta}_k,\label{eq:multinom}
\end{align}
with $\tilde{\boldsymbol{x}}:=(1,\boldsymbol{x}^\top)^\top$ and $\boldsymbol{\beta}_k=(\beta_{0,k},\boldsymbol{\beta}_{-1,k}^\top)^\top\in\mathbb{R}^{p+1}$ the class-specific coefficients, stacked as $\boldsymbol{\beta}=(\boldsymbol{\beta}_1^\top,\ldots,\boldsymbol{\beta}_K^\top)^\top\in\mathbb{R}^{K(p+1)}$. This is the symmetric parametrisation used by \texttt{glmnet}~\citep{glmnet|SM}. Henceforth, we write $\pi_k(\boldsymbol{x})$ whenever the dependence on the coefficients can be dropped. The coefficients admit an interpretation in terms of the relative odds of two classes: since $\pi_k(\boldsymbol{x})/\pi_{k'}(\boldsymbol{x})=\exp(\eta_k(\boldsymbol{x})-\eta_{k'}(\boldsymbol{x}))$, for a predictor $X_j$ the factor $\exp(\beta_{j,k}-\beta_{j,k'})$ is the multiplicative change in the odds of class $k$ vs.\ class $k'$ per unit increase of $X_j$, provided other predictors are held~constant.

For $K=2$, the model only depends on the contrast $\boldsymbol{\beta}_2-\boldsymbol{\beta}_1\in\mathbb{R}^{p+1}$, which, with a slight abuse of notation, we also denote by $\boldsymbol{\beta}$ in this case. Then, \eqref{eq:multinom} gives $\pi_2(\boldsymbol{x};\boldsymbol{\beta})=\mathrm{logistic}(\tilde{\boldsymbol{x}}^\top\boldsymbol{\beta})$ with $\mathrm{logistic}(u):=1/(1+e^{-u})$, which is ordinary logistic regression, and $e^{\beta_j}$ is then the multiplicative change in the odds of class $2$ vs.\ class $1$ per unit increase of $X_j$. This interpretation of the coefficients in terms of odds is used in Section~\ref{sec:res-interp}.

Regularisation in the form of shrinkage is needed to fit these high-dimensional models. It is enforced through an elastic net penalty that, after standardising the predictors, estimates $\boldsymbol{\beta}$ from the sample $\{(\boldsymbol{x}_i,y_i)\}_{i=1}^n$ as
\begin{align}
    \hat{\boldsymbol{\beta}}_{\lambda}:=\arg\min_{\boldsymbol{\beta}\in\mathbb{R}^{K(p+1)}}\left\{-\ell(\boldsymbol{\beta})+\lambda\sum_{k=1}^K\left(\gamma\|\boldsymbol{\beta}_{-1,k}\|_1+(1-\gamma)\|\boldsymbol{\beta}_{-1,k}\|_2^2\right)\right\},\label{eq:eln}
\end{align}
where $\ell(\boldsymbol{\beta})=n^{-1}\sum_{i=1}^n\sum_{k=1}^K 1_{\{y_i=k\}}\log\pi_k(\boldsymbol{x}_i;\boldsymbol{\beta})$ is the average multinomial log-likelihood, the intercepts are left unpenalised, and the $\ell_1$ penalty is the ungrouped multinomial lasso of \texttt{glmnet}. Lasso ($\gamma=1$) zeroes coefficients, facilitating interpretation; ridge ($\gamma=0$) imposes global shrinkage.

We focus on the ridge estimator, which admits the simple asymptotic inference described next, unlike the more convoluted selective and debiasing approaches required for lasso \citep[Sections~6.3 and 6.4]{Hastie2015|SM}. In the ridge case, the penalty also resolves, for the slopes, the common-shift unidentifiability by which $\pi_k(\boldsymbol{x};\boldsymbol{\beta})$ is invariant under $\boldsymbol{\beta}_{k}\mapsto\boldsymbol{\beta}_{k}+\boldsymbol{c}$, $k=1,\ldots,K$, for any $\boldsymbol{c}\in\mathbb{R}^{p+1}$: such a shift increases the ridge penalty $\sum_{k=1}^K\|\boldsymbol{\beta}_{-1,k}\|_2^2$, so the minimiser automatically satisfies $\sum_{k=1}^K\beta_{j,k}=0$, $j=1,\ldots,p$. A single slope is therefore interpretable on its own: $e^{\beta_{j,k}}$ is the multiplicative change, per unit increase of $X_j$, in the ratio of $\pi_k(\boldsymbol{x})$ to the geometric mean $(\prod_{k'=1}^K\pi_{k'}(\boldsymbol{x}))^{1/K}$ of all the class probabilities. This interpretation is used in Section~\ref{sec:res-multi}.

\subsection{Inference for ridge regularisation}
\label{sec:ridinf}

We next provide inferential results for the multinomial logistic ridge regression. The derivations of these results are detailed in Section~\ref{sec:app-inference}; only the main statements are reported here.

The ridge estimator $\hat{\boldsymbol{\beta}}_{\lambda}$, and hence the inference below, targets the fixed-design ridge coefficients
\begin{align}
    \boldsymbol{\beta}_{\lambda}:=\arg\min_{\boldsymbol{\beta}\in\mathbb{R}^{K(p+1)}}\left\{-\mathrm{E}[\ell(\boldsymbol{\beta})\mid \boldsymbol{x}_1,\ldots,\boldsymbol{x}_n]+\lambda\sum_{k=1}^K\|\boldsymbol{\beta}_{-1,k}\|_2^2\right\},\label{eq:asympbias}
\end{align}
which are a shrunken version of the unpenalised coefficients; the expectation, like every expectation below, is over the responses with the design $\boldsymbol{x}_1,\ldots,\boldsymbol{x}_n$ held fixed. Approximate (fixed-$\lambda$) $100(1-\alpha)\pct$ confidence intervals for the components of the target \eqref{eq:asympbias} are
\begin{align}
    \mathrm{CI}_{1-\alpha}(\beta_{\lambda,j,k})=\left(\hat{\beta}_{\lambda,j,k}-z_{1-\alpha/2}\sqrt{\hat{\Sigma}_{\lambda,(j,k)}},\ \hat{\beta}_{\lambda,j,k}+z_{1-\alpha/2}\sqrt{\hat{\Sigma}_{\lambda,(j,k)}}\right),\label{eq:cis}
\end{align}
with $z_{1-\alpha/2}$ the $(1-\alpha/2)$-quantile of a standard normal and $\hat{\Sigma}_{\lambda,(j,k)}$ the diagonal entry of $\hat{\boldsymbol{\Sigma}}_{\lambda}$ for $\beta_{j,k}$. Above, $\hat{\boldsymbol{\Sigma}}_{\lambda}$ estimates the approximate covariance matrix $\boldsymbol{\Sigma}_{\lambda}$ of $\hat{\boldsymbol{\beta}}_{\lambda}$, which depends on $\boldsymbol{\beta}_\lambda$, by evaluating it at $\hat{\boldsymbol{\beta}}_{\lambda}$ (Section~\ref{sec:app-inference}). Throughout, we take $\alpha=0.05$ and examine the slopes simultaneously, $m=p$ of them in the binary model and $m=Kp$ in the multinomial ones.

Given the large number $m$ of slopes tested, they are selected with the Benjamini--Hochberg procedure \citep{BenjaminiHochberg1995|SM} at the $5\pct$ False Discovery Rate (FDR): with the marginal $p$-values of the Wald tests of $\beta_{\lambda,j,k}=0$ sorted increasingly, the $R=\max\{i:p_{(i)}\leq i\alpha/m\}$ smallest ones are selected. The intervals reported for the selected slopes are \eqref{eq:cis} with $z_{1-R\alpha/(2m)}$ in place of $z_{1-\alpha/2}$, the False Coverage Rate (FCR) adjustment of \citet{BenjaminiYekutieli2005|SM}, which bounds the expected proportion of selected intervals failing to cover their target by $\alpha$ for independent test statistics and by $\alpha\sum_{j=1}^{m}1/j$ under arbitrary dependence \citep[Theorems~1 and 4, and Remark~1]{BenjaminiYekutieli2005|SM}. By construction, all the FCR intervals of the selected slopes exclude zero. Section~\ref{sec:app-theory} checks by simulation that the intervals \eqref{eq:cis} are conservative in the three problems, so the features they flag rest on stronger evidence than the nominal level suggests.

The confidence intervals for the class probabilities at a new observation $\boldsymbol{x}_0$ are obtained by the delta method on the logit scale and logistic backtransformation, giving
\begin{align}
    \mathrm{CI}_{1-\alpha}(\pi_k(\boldsymbol{x}_0))=\mathrm{logistic}\left(\mathrm{logit}(\hat{\pi}_k(\boldsymbol{x}_0))\pm z_{1-\alpha/2}\,\mathrm{se}\big(\mathrm{logit}(\hat{\pi}_k(\boldsymbol{x}_0))\big)\right).\label{eq:predci}
\end{align}
The interval \eqref{eq:predci} lies strictly inside $(0,1)$ and does not degenerate near the boundary, unlike a Wald interval built directly on the probability.

To compare two candidates \emph{between} them, we consider a Wald confidence interval for the log-odds contrast $\eta_k(\boldsymbol{x}_0)-\eta_{k'}(\boldsymbol{x}_0)$,
\begin{align}
    \mathrm{CI}_{1-\alpha}(\eta_k(\boldsymbol{x}_0)-\eta_{k'}(\boldsymbol{x}_0))=\hat{\eta}_k(\boldsymbol{x}_0)-\hat{\eta}_{k'}(\boldsymbol{x}_0)\pm z_{1-\alpha/2}\,\mathrm{se}\big(\hat{\eta}_k(\boldsymbol{x}_0)-\hat{\eta}_{k'}(\boldsymbol{x}_0)\big),\label{eq:contrastci}
\end{align}
whose sign is that of $\pi_k(\boldsymbol{x}_0)-\pi_{k'}(\boldsymbol{x}_0)$. An interval \eqref{eq:contrastci} excluding zero implies the ordering of the two candidates at the $100(1-\alpha)\pct$ confidence level, as used in Sections~\ref{sec:res-ale}--\ref{sec:res-multi}. The probability difference is also reported as the effect size.

We fit \eqref{eq:eln} with the R package \texttt{glmnet}~\citep{glmnet|SM}, selecting $\lambda$ by stratified $10$-fold cross-validation on the multinomial deviance under the \emph{one-standard-error rule}: $\hat{\lambda}_{1\mathrm{SE}}$ is the largest penalty (hence giving the simplest model) whose cross-validated deviance (well-located minima, unlike misclassification error) lies within one standard error of the minimum. In the parametrisation of \eqref{eq:eln}, the reported ridge penalties are $\lambda=\lambda_{\texttt{glmnet}}/2$ for the multinomial fits and $\lambda=\lambda_{\texttt{glmnet}}$ for the binomial one.\footnote{The predictors reach \texttt{glmnet} already standardised with the $n-1$ divisor, while \texttt{glmnet} standardises internally with $n$. The penalty actually implemented is therefore $\boldsymbol{P}_{\lambda}$ of Section~\ref{sec:app-inference} with $n$ replaced by $n-1$.} The estimated covariance matrix $\hat{\boldsymbol{\Sigma}}_{\lambda}$ and the confidence intervals \eqref{eq:cis}--\eqref{eq:contrastci} were implemented directly using the formulae of Section~\ref{sec:app-inference}.

\section{Random forest}
\label{sec:rf}

Random forests \citep{breiman2001random|SM} with $5{,}000$ trees, grown as probability forests, were fitted with the \texttt{ranger} \citep{ranger|SM} R package as engine in \texttt{tidymodels}; their two tuned quantities, \texttt{mtry} and the minimum node size, were selected by maximising accuracy on the same cross-validation folds used for the remaining models, over ten values of \texttt{mtry} between $1$ and $p$ and minimum node sizes $2$, $10$, and $20$. The forest is tuned at the cross-validation optimum, not with the one-standard-error rule, which favours it over the multinomial logistic models.

\section{Automated machine learning}
\label{sec:automl}

To benchmark the previous models against an automated model-search approach, we considered the H2O AutoML framework \citep{LeDell2020|SM}, accessed from the \texttt{tidymodels} suite. AutoML trains and tunes a diverse collection of classifiers (regularised linear models, gradient boosting machines, random forests, extremely randomised trees, \texttt{XGBoost}, and deep learning), and then stacks the best-performing ones into ensembles. We capped each search at $500$ models, although an H2O search may train more models than that: the leaderboards of the binary, six-class, and five-class searches hold $\gpNAutomlModels$, $\gpAleNAutomlModels$, and $\gpMultiNAutomlModels$ models, respectively, stacked ensembles included. All the candidate models were evaluated with the same cross-validation folds used in the rest of the analyses, on the Area Under the Curve (AUC) for the binary problem and the mean per-class error for the multi-class ones. The leader model of the search was then evaluated on the test subset exactly as the remaining~classifiers.

\section{Model evaluation}
\label{sec:modcomp}

To compare the performance of the competing models, we first use the Accuracy (Acc), the proportion of correct classifications of a model on the test subset. This simple and interpretable metric is well suited to the binary problem, which is highly balanced: the proportion of the majority class (Perez) is $\gpNPerez/\gpNKnown\approx\gpPropMajority$. We complement it with the macro $\mathcal{F}_1$ score, henceforth just $\mathcal{F}_1$, in its averaged-$F_1$ form \citep[Equation~(2)]{Opitz2019|SM}, the unweighted average of the per-class $F_1$ scores, each obtained by treating one class as the positive one; a class that is never predicted contributes $F_1=0$ to the average, by the zero-denominator convention of \citet[Section~1]{Opitz2019|SM}. $\mathcal{F}_1$ is especially relevant for the imbalanced multi-class problems of Sections~\ref{sec:res-ale} and~\ref{sec:res-multi}. For the binary problem we also report the AUC, assigning by convention $\mathrm{AUC}=0.5$ to the constant-score majority-class baseline. All class predictions are based on the most probable class.

Acknowledging the variability in model comparison, we used bootstrap resampling to assess the significance of the differences in Acc, and analogously in $\mathcal{F}_1$, between two fitted models $M_1$ and $M_2$. Each of $B=\gpNBoot$ bootstrap resamples redraws the test arias with replacement, each label jointly with its two predictions (the models are not retrained), and recomputes the Acc difference $\Delta^{*b}(M_1,M_2):=\mathrm{Acc}^{*b}(M_1)-\mathrm{Acc}^{*b}(M_2)$; the percentile $100(1-\alpha)\pct$ confidence interval $\mathrm{CI}(M_1,M_2)$ for the Acc difference follows from the empirical quantiles of $\{\Delta^{*b}\}_{b=1}^{B}$. If zero belongs to $\mathrm{CI}(M_1,M_2)$, the difference is not significant at level $\alpha$, given the fitted models and the test-set variability. Whether $M_1$ is significantly \emph{better} than $M_2$ is tested one-sidedly, $H_0\colon \mathrm{Acc}(M_1)=\mathrm{Acc}(M_2)$ vs.\ $H_1\colon \mathrm{Acc}(M_1)>\mathrm{Acc}(M_2)$, through the bootstrap $p$-value $p_{M_1>M_2}:=(B+1)^{-1}\big\{1+\sum_{b=1}^B1_{\{\Delta^{*b}(M_1,M_2) \leq 0\}}\big\}$.

\section{Derivations of the asymptotic inference}
\label{sec:app-inference}

This section derives the approximate covariance matrix $\boldsymbol{\Sigma}_{\lambda}$ of the ridge estimator $\hat{\boldsymbol{\beta}}_{\lambda}$ and the standard errors of the intervals \eqref{eq:cis}, \eqref{eq:predci}, and \eqref{eq:contrastci}. Throughout, $\otimes$ is the Kronecker product: for a $K$-vector $\boldsymbol{a}$ and a $(p+1)$-vector $\boldsymbol{b}$, $\boldsymbol{a}\otimes\boldsymbol{b}=(a_1\boldsymbol{b}^\top,\ldots,a_K\boldsymbol{b}^\top)^\top$, and for matrices $\boldsymbol{A}\otimes\boldsymbol{B}$ is the block matrix with $(k,k')$ block $A_{kk'}\boldsymbol{B}$. This is the class-major order in which the coefficients $\boldsymbol{\beta}=(\boldsymbol{\beta}_1^\top,\ldots,\boldsymbol{\beta}_K^\top)^\top$ are stacked.

For an independent sample $\{(\boldsymbol{x}_i,y_i)\}_{i=1}^n$, let $y_{ik}:=1_{\{y_i=k\}}$, $\boldsymbol{y}_i:=(y_{i1},\ldots,y_{iK})^\top$, and $\boldsymbol{\pi}_i(\boldsymbol{\beta}):=(\pi_1(\boldsymbol{x}_i;\boldsymbol{\beta}),\ldots,\pi_K(\boldsymbol{x}_i;\boldsymbol{\beta}))^\top$ as defined in \eqref{eq:multinom}. The multinomial logistic regression model poses
\begin{align*}
    \boldsymbol{y}_i\mid \boldsymbol{x}_i\sim \mathrm{Mult}(1,\boldsymbol{\pi}_i(\boldsymbol{\beta}))
\end{align*}
which we assume to hold at the true coefficients $\boldsymbol{\beta}_0$. The design $\boldsymbol{x}_1,\ldots,\boldsymbol{x}_n$ is held fixed throughout, so every expectation and variance below is conditional on it and, for the $K$-vector $\boldsymbol{y}_i$, is determined by the multinomial distribution,
\begin{align}
    \mathrm{E}[\boldsymbol{y}_i]=\boldsymbol{\pi}_i(\boldsymbol{\beta}_0)\quad\text{and}\quad \mathrm{Var}[\boldsymbol{y}_i]=\mathrm{diag}(\boldsymbol{\pi}_i(\boldsymbol{\beta}_0))-\boldsymbol{\pi}_i(\boldsymbol{\beta}_0)\boldsymbol{\pi}_i(\boldsymbol{\beta}_0)^\top.\label{eq:multcov}
\end{align}
This is the multinomial response of \citet[Section~3.1.1]{Fahrmeir2001|SM}, there coded with $K-1$ dummies and here with all $K$ kept.

Differentiating $n\ell(\boldsymbol{\beta})$ with $\partial\eta_k(\boldsymbol{x}_i)/\partial\boldsymbol{\beta}_k=\tilde{\boldsymbol{x}}_i$ and $\partial\pi_k(\boldsymbol{x}_i)/\partial\eta_{k'}(\boldsymbol{x}_i)=\pi_k(\boldsymbol{x}_i)(\delta_{kk'}-\pi_{k'}(\boldsymbol{x}_i))$, $\delta_{kk'}$ the Kronecker delta, gives the score and the negative Hessian
\begin{align}
    \boldsymbol{U}(\boldsymbol{\beta})&:=\frac{\partial n\ell(\boldsymbol{\beta})}{\partial\boldsymbol{\beta}}=\sum_{i=1}^n(\boldsymbol{y}_i-\boldsymbol{\pi}_i(\boldsymbol{\beta}))\otimes\tilde{\boldsymbol{x}}_i,\label{eq:score}\\
    \boldsymbol{H}(\boldsymbol{\beta})&:=-\frac{\partial\boldsymbol{U}(\boldsymbol{\beta})}{\partial\boldsymbol{\beta}^\top}=\sum_{i=1}^n\big(\mathrm{diag}(\boldsymbol{\pi}_i(\boldsymbol{\beta}))-\boldsymbol{\pi}_i(\boldsymbol{\beta})\boldsymbol{\pi}_i(\boldsymbol{\beta})^\top\big)\otimes\tilde{\boldsymbol{x}}_i\tilde{\boldsymbol{x}}_i^\top.\label{eq:hess}
\end{align}
Only $\boldsymbol{y}_i$ is random in the score \eqref{eq:score}, with variance \eqref{eq:multcov}. Hence, for any $\boldsymbol{\beta}$, independence gives
\begin{align}
    \mathrm{Var}[\boldsymbol{U}(\boldsymbol{\beta})]=\sum_{i=1}^n\mathrm{Var}[\boldsymbol{y}_i]\otimes\tilde{\boldsymbol{x}}_i\tilde{\boldsymbol{x}}_i^\top=\boldsymbol{H}(\boldsymbol{\beta}_0).\label{eq:scorevar}
\end{align}
The score variance is thus the Fisher information, equal to the negative Hessian for the canonical link \citep[Section~3.4.1 and Appendix~A.1]{Fahrmeir2001|SM}.

The objective of \eqref{eq:eln}, for $\gamma=0$ and premultiplied by $n$, is $-n\ell(\boldsymbol{\beta})+(1/2)\boldsymbol{\beta}^\top\boldsymbol{P}_{\lambda}\boldsymbol{\beta}$, with $\boldsymbol{P}_{\lambda}:=\boldsymbol{I}_K\otimes\mathrm{diag}(0,2n\lambda,\stackrel{p}{\ldots},2n\lambda)$, so the ridge estimator solves the penalised score equation
\begin{align}
    \boldsymbol{\psi}(\hat{\boldsymbol{\beta}}_{\lambda})=\boldsymbol{0},\quad \boldsymbol{\psi}(\boldsymbol{\beta}):=\boldsymbol{U}(\boldsymbol{\beta})-\boldsymbol{P}_{\lambda}\boldsymbol{\beta}.\label{eq:esteq}
\end{align}
The minimiser $\boldsymbol{\beta}_{\lambda}$ in \eqref{eq:asympbias} solves the expected version of \eqref{eq:esteq}, $\mathrm{E}[\boldsymbol{\psi}(\boldsymbol{\beta}_{\lambda})]=\boldsymbol{0}$, the first-order condition of \eqref{eq:asympbias}. Hence $\boldsymbol{\psi}(\boldsymbol{\beta}_{\lambda})=\boldsymbol{\psi}(\boldsymbol{\beta}_{\lambda})-\mathrm{E}[\boldsymbol{\psi}(\boldsymbol{\beta}_{\lambda})]=\sum_{i=1}^n(\boldsymbol{y}_i-\mathrm{E}[\boldsymbol{y}_i])\otimes\tilde{\boldsymbol{x}}_i$ is a sum of independent mean-zero terms, asymptotically normal by the central limit theorem, with variance $\boldsymbol{H}(\boldsymbol{\beta}_0)$ by \eqref{eq:scorevar}. The Taylor expansion $\boldsymbol{0}=\boldsymbol{\psi}(\hat{\boldsymbol{\beta}}_{\lambda})\approx\boldsymbol{\psi}(\boldsymbol{\beta}_{\lambda})+\partial\boldsymbol{\psi}(\boldsymbol{\beta}_{\lambda})/\partial\boldsymbol{\beta}^\top\,(\hat{\boldsymbol{\beta}}_{\lambda}-\boldsymbol{\beta}_{\lambda})$, with $\partial\boldsymbol{\psi}(\boldsymbol{\beta})/\partial\boldsymbol{\beta}^\top=-\boldsymbol{H}(\boldsymbol{\beta})-\boldsymbol{P}_{\lambda}$ by \eqref{eq:hess}, gives
\begin{align}
    \hat{\boldsymbol{\beta}}_{\lambda}-\boldsymbol{\beta}_{\lambda}&\approx(\boldsymbol{H}(\boldsymbol{\beta}_{\lambda})+\boldsymbol{P}_{\lambda})^{+}\boldsymbol{\psi}(\boldsymbol{\beta}_{\lambda}),\label{eq:linear}\\
    \mathrm{Var}[\hat{\boldsymbol{\beta}}_{\lambda}]&\approx(\boldsymbol{H}(\boldsymbol{\beta}_{\lambda})+\boldsymbol{P}_{\lambda})^{+}\,\boldsymbol{H}(\boldsymbol{\beta}_0)\,(\boldsymbol{H}(\boldsymbol{\beta}_{\lambda})+\boldsymbol{P}_{\lambda})^{+},\label{eq:sandwich}
\end{align}
with the pseudo-inverse $(\cdot)^{+}$ needed because $\boldsymbol{H}(\boldsymbol{\beta})+\boldsymbol{P}_{\lambda}$ has one null direction, the common intercept shift $\boldsymbol{1}_K\otimes\boldsymbol{e}_1$ ($\boldsymbol{e}_1$ the first canonical vector of $\mathbb{R}^{p+1}$; the pseudo-inverse selects the $\hat{\boldsymbol{\beta}}_{\lambda}$ whose intercepts sum to zero, the normalisation \texttt{glmnet} uses). The linearisation \eqref{eq:linear} is the one behind the asymptotic normality of $Z$-estimators \citep[Theorem~5.41]{VanDerVaart1998|SM}, giving $\hat{\boldsymbol{\beta}}_{\lambda}\approx \mathcal{N}_{K(p+1)}(\boldsymbol{\beta}_{\lambda},\mathrm{Var}[\hat{\boldsymbol{\beta}}_{\lambda}])$.

The central term $\boldsymbol{H}(\boldsymbol{\beta}_0)$ of \eqref{eq:sandwich} involves $\boldsymbol{\beta}_0$; replacing it by $\boldsymbol{H}(\boldsymbol{\beta}_{\lambda})$ gives
\begin{align}
  \boldsymbol{\Sigma}_{\lambda}:=(\boldsymbol{H}(\boldsymbol{\beta}_{\lambda})+\boldsymbol{P}_{\lambda})^{+}\boldsymbol{H}(\boldsymbol{\beta}_{\lambda})(\boldsymbol{H}(\boldsymbol{\beta}_{\lambda})+\boldsymbol{P}_{\lambda})^{+},\label{eq:Sigmalambda}
\end{align}
the covariance of \citet[Section~2.1]{Zahid2013|SM} (in the $K-1$ free coordinates, with a plain inverse), which $\hat{\boldsymbol{\Sigma}}_{\lambda}$ evaluates at $\hat{\boldsymbol{\beta}}_{\lambda}$. The approximation $\hat{\boldsymbol{\beta}}_{\lambda}\approx \mathcal{N}_{K(p+1)}(\boldsymbol{\beta}_{\lambda},\hat{\boldsymbol{\Sigma}}_{\lambda})$ therefore yields the marginal approximate confidence intervals~\eqref{eq:cis}.

Two caveats are in order for \eqref{eq:cis}. First, the error of replacing $\boldsymbol{\beta}_0$ by $\boldsymbol{\beta}_{\lambda}$ in $\boldsymbol{\Sigma}_{\lambda}$ does not vanish as $n\to\infty$ with $\lambda$ fixed, so \eqref{eq:cis} is not asymptotically exact. The flatter probabilities of $\boldsymbol{\beta}_{\lambda}$ usually increase the central term, giving wider (more conservative) intervals. Second, these asymptotics take $K$, $p$, and $\lambda$ fixed as $n\to\infty$ and, while $\lambda$ is stable because \texttt{glmnet}'s parametrisation penalises the \emph{average} log-likelihood, $K$ and $p$ can be relatively large in practice. Section~\ref{sec:app-theory} checks by simulation the coverage of \eqref{eq:cis} in the tackled classification problems.

For $K=2$, the log-likelihood depends on the coefficients only through the contrast $\boldsymbol{\beta}=\boldsymbol{\beta}_2-\boldsymbol{\beta}_1$, and the sum-to-zero identity $\boldsymbol{\beta}_{-1,1}=-\boldsymbol{\beta}_{-1,2}=-\boldsymbol{\beta}_{-1}/2$ gives $\lambda(\|\boldsymbol{\beta}_{-1,1}\|_2^2+\|\boldsymbol{\beta}_{-1,2}\|_2^2)=(\lambda/2)\|\boldsymbol{\beta}_{-1}\|_2^2$.~Hence $\hat{\boldsymbol{\beta}}_{\lambda}$ is the logistic ridge estimator with penalty $\lambda/2$, and \eqref{eq:score} and \eqref{eq:hess} specialise to $\boldsymbol{U}(\boldsymbol{\beta})=\sum_{i=1}^n(y_{i2}-\pi_2(\boldsymbol{x}_i))\tilde{\boldsymbol{x}}_i$ and $\boldsymbol{H}(\boldsymbol{\beta})=\mathbb{X}^\top\boldsymbol{V}\mathbb{X}$, with $\mathbb{X}$ the $n\times(p+1)$ design matrix with rows $\tilde{\boldsymbol{x}}_i^\top$ and $\boldsymbol{V}=\mathrm{diag}(\pi_2(\boldsymbol{x}_1)(1-\pi_2(\boldsymbol{x}_1)),\ldots,\pi_2(\boldsymbol{x}_n)(1-\pi_2(\boldsymbol{x}_n)))$. Therefore, \eqref{eq:Sigmalambda} becomes
\begin{align}
    \boldsymbol{\Sigma}_{\lambda}=(\mathbb{X}^\top\boldsymbol{V}\mathbb{X}+\boldsymbol{P}_{\lambda/2})^{-1}(\mathbb{X}^\top\boldsymbol{V}\mathbb{X})(\mathbb{X}^\top\boldsymbol{V}\mathbb{X}+\boldsymbol{P}_{\lambda/2})^{-1}\label{eq:cessie}
\end{align}
with $\boldsymbol{P}_{\lambda/2}=\mathrm{diag}(0,n\lambda,\stackrel{p}{\ldots},n\lambda)$, now with a plain inverse since the single intercept is identified. This is the covariance matrix given in \citet[Section~2]{Cessie1992|SM}, modulo their design having no intercept and their penalty having a different parametrisation.

We now derive \eqref{eq:predci} and \eqref{eq:contrastci}. At a new predictor $\boldsymbol{x}_0$, let $\boldsymbol{\eta}_0:=(\eta_1(\boldsymbol{x}_0),\ldots,\eta_K(\boldsymbol{x}_0))^\top=(\boldsymbol{I}_K\otimes\tilde{\boldsymbol{x}}_0)^\top\boldsymbol{\beta}$ and $\boldsymbol{\pi}_0:=(\pi_1(\boldsymbol{x}_0),\ldots,\pi_K(\boldsymbol{x}_0))^\top$, with estimates $\hat{\boldsymbol{\eta}}_0$ and $\hat{\boldsymbol{\pi}}_0$ at $\hat{\boldsymbol{\beta}}_{\lambda}$. Since $\boldsymbol{\eta}_0$ is linear in $\boldsymbol{\beta}$, \eqref{eq:sandwich} and \eqref{eq:Sigmalambda} readily give the approximation
\begin{align}
    \mathrm{Var}[\hat{\boldsymbol{\eta}}_0]\approx\boldsymbol{\Omega}_0:=(\boldsymbol{I}_K\otimes\tilde{\boldsymbol{x}}_0)^\top\boldsymbol{\Sigma}_{\lambda}(\boldsymbol{I}_K\otimes\tilde{\boldsymbol{x}}_0).\label{eq:vareta}
\end{align}
A delta method \citep[Theorem~3.1]{VanDerVaart1998|SM} carries \eqref{eq:vareta} to the logit scale on which \eqref{eq:predci} is built. The map $\boldsymbol{\eta}_0\mapsto\mathrm{logit}(\pi_k(\boldsymbol{x}_0))$ composes the softmax with the logit, so the chain rule, applied to $\partial\pi_k/\partial\eta_{k'}=\pi_k(\delta_{kk'}-\pi_{k'})$ and $\partial\mathrm{logit}(\pi)/\partial\pi=1/(\pi(1-\pi))$, gives the gradient $\partial\,\mathrm{logit}(\pi_k(\boldsymbol{x}_0))/\partial\boldsymbol{\eta}_0=(\boldsymbol{e}_k-\boldsymbol{\pi}_0)/(1-\pi_k(\boldsymbol{x}_0))$, with $\boldsymbol{e}_k$ the $k$th canonical vector of $\mathbb{R}^K$. Hence
\begin{align}
    \mathrm{se}^2\big(\mathrm{logit}(\hat{\pi}_k(\boldsymbol{x}_0))\big):=\frac{(\boldsymbol{e}_k-\hat{\boldsymbol{\pi}}_0)^\top\boldsymbol{\Omega}_0(\boldsymbol{e}_k-\hat{\boldsymbol{\pi}}_0)}{(1-\hat{\pi}_k(\boldsymbol{x}_0))^2},\label{eq:deltapred}
\end{align}
all quantities being evaluated at $\hat{\boldsymbol{\beta}}_{\lambda}$. The interval \eqref{eq:predci} is the Wald interval for $\mathrm{logit}(\pi_k(\boldsymbol{x}_0))$ with the standard error \eqref{eq:deltapred}, mapped back through the logistic function. For $K=2$, $\boldsymbol{e}_2-\boldsymbol{\pi}_0=\pi_1(\boldsymbol{x}_0)(-1,1)^\top$, so $\partial\,\mathrm{logit}(\pi_2(\boldsymbol{x}_0))/\partial\boldsymbol{\eta}_0=(-1,1)^\top$ and the map is linear, $\mathrm{logit}(\pi_2(\boldsymbol{x}_0))=\eta_2(\boldsymbol{x}_0)-\eta_1(\boldsymbol{x}_0) =\tilde{\boldsymbol{x}}_0^\top\boldsymbol{\beta}$. Then, \eqref{eq:predci} is the Wald interval for $\tilde{\boldsymbol{x}}_0^\top\boldsymbol{\beta}$ with variance $\tilde{\boldsymbol{x}}_0^\top\boldsymbol{\Sigma}_{\lambda}\tilde{\boldsymbol{x}}_0$ from \eqref{eq:cessie}, mapped back through the logistic.

The log-odds contrast $\eta_k(\boldsymbol{x}_0)-\eta_{k'}(\boldsymbol{x}_0)$ is linear in $\boldsymbol{\eta}_0$, so the standard error in \eqref{eq:contrastci} is, by \eqref{eq:vareta}, $(\Omega_{0,kk}+\Omega_{0,k'k'}-2\,\Omega_{0,kk'})^{1/2}$.

\section{Coverage of the interval construction}
\label{sec:app-theory}

The intervals of Section~\ref{sec:logreg} are derived using large-$n$ fixed-$(p,K)$ asymptotics, but the three classification problems have settings that deviate from it: the binary design has about one and a half times as many free parameters as arias, while the two multi-class analyses have nearly four times as many. As a consequence, the true confidence of the confidence intervals can be different from the nominal one. We measure this effect with a simulation study that reproduces each problem as closely as possible, rerunning the inferential analysis on data whose generating process is known. Figure~\ref{fig:coverage} collects the results.

Each problem keeps its own design $(K,n,p)$. The truth is set to the model fitted on all the arias with known authorship (the final fits of Section~\ref{sec:results}) and $\lambda$ is fixed at the $\hat{\lambda}_{1\mathrm{SE}}$ selected for that fit. The responses are redrawn from the truth using a multinomial with conditional probabilities \eqref{eq:multinom}, so the estimand is the fixed-design ridge coefficient \eqref{eq:asympbias} at that penalty. Each of the $\gpCovReps$ Monte Carlo replicates refits the ridge at this same $\lambda$ and computes the confidence intervals \eqref{eq:cis} of all its slopes at the $95\pct$, $90\pct$, and $80\pct$ confidence levels.

\begin{figure}[!ht]
  \centering
  \includegraphics[width=\textwidth, keepaspectratio]{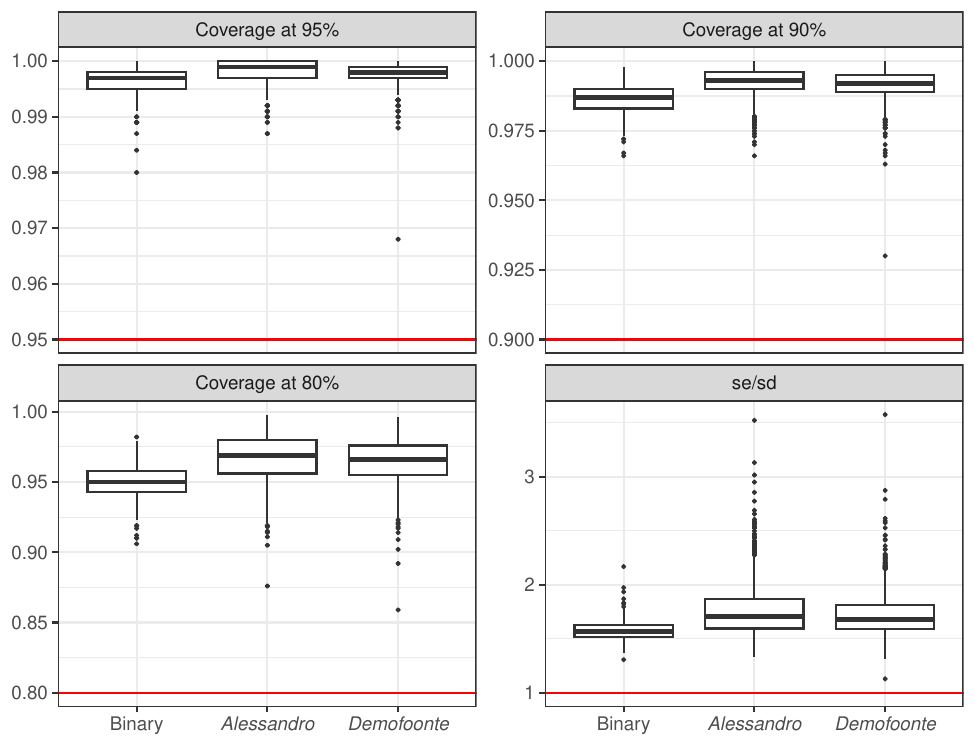}
  \caption{Coverage study over $\gpCovReps$ Monte Carlo replicates. Boxplots, over the slopes of each problem (binary, \textit{Alessandro nell'Indie}, and \textit{Demofoonte}), of the empirical coverage of the confidence intervals \eqref{eq:cis} at the $95\pct$, $90\pct$, and $80\pct$ confidence levels, each slope's coverage computed over the replicates, and of the ratio $\mathrm{se}/\mathrm{sd}$ of the average standard error in the confidence intervals to the Monte Carlo standard deviation of the estimator. The red lines mark the nominal levels and the unit ratio.}
  \label{fig:coverage}
\end{figure}

The intervals cover at least nominally in the three problems and at the three levels, slope by slope, and they do so conservatively. The standard errors exceed the sampling variability of the estimator for every slope, by a median factor over the slopes between $\gpCovSeratioBinary$ and $\gpCovSeratioAlessandro$, i.e., making the intervals between $\gpCovWidthBinaryPct\pct$ and $\gpCovWidthAlessandroPct\pct$ wider than they would be under ideal conditions. Nevertheless, conservatism is the direction that protects the claims of Section~\ref{sec:results}. The conservatism is strongest in the multi-class analyses, most of all the six-class one, so the intervals of Tables~\ref{tab:alescreen} and~\ref{tab:multiclass} should be read as conservative bounds.

\section{Correlated features behind the selected markers}
\label{sec:corr}

Because of the filtering of correlated predictors in Section~\ref{sec:statanalysis}, each marker selected by the binary model (Section~\ref{sec:res-attr}) can be representative of a group of highly correlated features:
\begin{itemize}
  \item \texttt{SoundVa\_LowestNoteIndex}: highly correlated ($\rho=\gpCorrLownAmbitus$) with the width of the viola range because, in this corpus, violas that reach lower also tend to span wider ranges (even if the two features describe musically distinct traits).
  \item \texttt{SoundVa\_DescendingIntervallicStd}: leads a cluster of descending-motion features, with its part-wise duplicate at $\rho=\gpCorrVadescTwin$ (the extraction carries a single viola part, so the part- and sound-level features coincide) and the share of descending viola octaves at $\rho=\gpCorrVadescOctaves$.
  \item \texttt{Harmony\_Chords\_Grouping\_2T\_PerTime}: stands for the tonic harmony as a whole: its mode-sensitive counterpart (\texttt{Harmony\_Chords\_Grouping\_1T\_PerTime}, $\rho=\gpCorrTonicOnet$) and the share of I chords ($\rho=\gpCorrTonicChordi$).
  \item \texttt{Score\_Degree1\_Per\_relative} and \texttt{Score\_Degree6\_Per\_relative}: no close substitute. Their strongest correlates are only moderate, the share of stepwise motion of the score for the first degree ($\rho=\gpCorrDegoneStepwise$) and the share of I chords for the sixth ($\rho=\gpCorrDegsixChordi$), and such associations need not reflect any direct musical relation between the traits.
\end{itemize}

The same holds for the dynamic markers selected by the five-class \textit{Demofoonte} model (Section~\ref{sec:res-multi}):
\begin{itemize}
  \item \texttt{Score\_DynMean\_weighted} and \texttt{Score\_DynMean}: the louder dynamic level of Hasse, weighted by the duration of each marking and unweighted. The weighted level is moderately related to the wind writing, correlating at $\rho=\gpCorrDynOboe$ with the presence of oboes.
  \item \texttt{PartBs\_DynMean}: Latilla's louder bass, whose loudness is that of the whole string body ($\rho=\gpCorrBsdynVa$ with the mean dynamic level of the violas, $\rho=\gpCorrBsdynVn$ with that of the first violins).
\end{itemize}

\clearpage


\fi

\end{document}